\documentclass[12pt, reqno]{amsart}
\usepackage{mathrsfs}
\usepackage{amsfonts,amsmath,amssymb,amsthm,color,comment}
\usepackage[hidelinks]{hyperref}
\usepackage{appendix}
\usepackage[pdftex]{graphicx}
\IfFileExists{bbm.sty}{\usepackage{bbm}}{\let\mathbbm\mathbf}
\usepackage{array}
\newcolumntype{L}{>{\centering\arraybackslash}m{2.5cm}}
\usepackage{multirow}
\usepackage{xcolor}
\usepackage[percent]{overpic}
\usepackage{mathtools}

\newtheorem{thm}{Theorem}[section]
\newtheorem{lem}[thm]{Lemma}
\newtheorem{prop}[thm]{Proposition}
\newtheorem{coro}[thm]{Corollary}

\theoremstyle{definition}

\theoremstyle{remark}
\newtheorem{rmk}[thm]{Remark}
\numberwithin{equation}{section}

\newcommand{\Cov}{\mathrm{Cov}}
\newcommand{\Var}{\mathrm{Var}}

\newcommand{\ind}{\mathbbm{1}}

\newcommand{\tr}{\mathrm{tr}}

\newcommand{\kb}{\Delta_{\mathrm{KB}}}

\newcommand{\R}{\mathbb{R}}

\newcommand{\E}{\mathbb{E}}

\begin{document}
\setcounter{page}{1}

\color{black}

\centerline{}
\centerline{}
\title[R\'enyi entropy increments of weighted log-concave sums and differences]{R\'enyi entropy increments of weighted log-concave sums and differences}
\author[Zhen Fu, and Jiange Li]{Zhen Fu, and Jiange Li} 
\address{(Z.F, J.L) Institute for Advanced Study in Mathematics, Harbin Institute of Technology, China}
\email{zhenfu@stu.hit.edu.cn, jiange.li@hit.edu.cn}


\begin{abstract}
We study R\'enyi entropy increments of weighted sums and differences of independent log-concave random vectors. For weighted sums of independent copies, we establish a functional-to-geometric transfer principle that reduces optimal entropy-increment bounds to convolution inequalities for convex bodies. This principle yields improved dimension-linear bounds for both min-entropy and Shannon entropy. In particular, we relate weighted min-entropy increments to a weighted K\"ovner--Besicovitch measure of symmetry and obtain an exponential improvement in the upper bound for Hadwiger's covering problem. For Shannon entropy, we use Gaussian tilts to establish a strictly positive improvement over the classical dimension-linear bound, with explicit dependence on the weights. For weighted differences of independent, not necessarily identically distributed, log-concave random vectors, we prove a sharp R\'enyi entropy inequality for all orders $1\le p\le\infty$, with an explicit correction term accounting for the mismatch between the input distributions.
\end{abstract}

\maketitle


\section{Introduction}

Let $X$ be a random vector taking values in $\mathbb R^d$ with density $f$ with respect to Lebesgue measure. Its \textit{R\'enyi entropy} of order $p\in(0,1)\cup(1,\infty)$ is defined by
$$
h_p(X):=\frac{1}{1-p}
\log\int_{\mathbb R^d}f(x)^p\,dx.
$$
The definition extends continuously to the endpoints $p=1$ and $p=\infty$ as follows
$$
h_1(X):=-\int_{\mathbb R^d}f(x)\log f(x)\,dx,
\qquad
h_\infty(X):=-\log\|f\|_\infty.
$$
These are known as the \textit{Shannon entropy} (or differential entropy) and the \textit{min-entropy}, respectively. The subscript is usually omitted for the Shannon entropy. R\'enyi entropies of different orders capture different aspects of the size of a distribution: the Shannon entropy reflects its overall spread, whereas the min-entropy is determined by the peak of the density. A particularly useful feature of R\'enyi entropy is that all orders coincide for uniform distributions. Indeed, if $U_K$ is uniformly distributed on a measurable set $K$ of finite positive volume, then $h_p(U_K)=\log |K|$ for all $0<p\le\infty$. Entropy therefore extends the logarithmic volume of a set to general probability distributions. This provides a natural connection between information-theoretic inequalities and geometric and functional inequalities.

A fundamental result describing the growth of entropy under the addition of independent random vectors is the classical \textit{entropy power inequality} (EPI), established by Shannon \cite{Sha48} (and Stam \cite{Sta59}). It states that,
for independent random vectors $X,Y$ in $\R^d$ for which the relevant entropies exist,
\begin{equation}\label{eq:epi}
e^{\frac{2}{d}h(X+Y)}
\geq e^{\frac{2}{d}h(X)}
+e^{\frac{2}{d}h(Y)}.
\end{equation}
Equality holds if and only if $X$ and $Y$ are Gaussian random vectors with proportional covariance matrices. Originally motivated by the study of channel capacity in information theory, the EPI is closely connected to geometric and functional inequalities across a variety of mathematical fields, perhaps most notably the Brunn-Minkowski inequality (BMI) in convex geometry. Both express fundamental principles governing the growth of entropy or volume under addition. This relationship has inspired numerous extensions, including analogues for general Rényi entropies \cite{BC15,Li18}. We refer to \cite{Gar02,MMX17} for comprehensive background and further connections among the EPI, the BMI and many other geometric and functional inequalities.

The EPI provides a lower bound on the entropy of a sum of independent random vectors. A natural complementary question asks how large the entropy increase can be. Such reverse forms of the EPI require additional assumptions on the distributions of the summands. In this paper, we focus on log-concave random vectors—a class that includes Gaussian and exponential distributions as well as uniform distributions on convex bodies, and that plays a central role in convex geometry, high-dimensional probability, and statistics.  A function $f:\mathbb R^d\to[0,\infty)$ is called \textit{log-concave} if it can be written as $f(x)=e^{-V(x)}$, where $V(x)$ is an extended-valued convex function. Equivalently, $\log f$ is concave on its support. The superlevel sets of a log-concave function are convex, which makes log-concave densities natural functional counterparts of convex bodies.

A reverse form of the EPI was first studied by Bobkov and Madiman \cite{BM12} in the log-concave setting. Their result bounds the entropy of a sum of independent log-concave random vectors from above, up to a universal multiplicative constant, after suitable volume-preserving affine transformations of the summands. This is closely related to V. Milman's reverse Brunn-Minkowski inequality \cite{Mil86}, in which a comparable upper bound for the volume of a Minkowski sum is obtained after placing the convex bodies in suitable positions. These results demonstrate that reverse entropy and volume inequalities are intimately tied to the geometry and relative positions of their inputs.

In the present work, we investigate a more specific but potentially sharper setting: weighted sums and differences of independent copies of a log-concave random vector. Given $a,b>0$ and independent, identically distributed (i.i.d.) log-concave random vectors $X,Y$, we study the entropy increments
$$
h_p(aX+bY)-h_p(X)
\qquad\text{and}\qquad
h_p(aX-bY)-h_p(X),
$$
together with the corresponding optimal bounds. Here, the i.i.d.\ assumption is significant. Unlike the general setting of reverse EPI, the two summands already have the same distribution and therefore share the same shape and orientation. This removes the need to optimize over independent affine transformations and makes it possible to investigate sharp bounds directly in terms of the weights and the geometry of a single underlying distribution. As we shall see, the two operations lead to different geometric structures: Weighted sums are governed by Minkowski interpolation and convolution profiles, whereas weighted differences are closely related to overlap inequalities for difference bodies.

The central aim of this paper is to understand how the geometry of convex bodies governs entropy growth for log-concave distributions. We first establish an exact functional-to-geometric transfer principle, which reduces optimal dimension-linear entropy bounds for weighted sums to convolution inequalities for convex bodies. We then use this principle to connect min-entropy growth with the K\"ovner--Besicovitch measure of symmetry and Hadwiger's covering problem, and to obtain improved Shannon entropy bounds through Gaussian tilting. Finally, for weighted differences of independent, not necessarily
identically distributed, log-concave random vectors, we establish a sharp Rényi entropy inequality for all orders $1\le p\le\infty$, with a translation-invariant correction term that measures the mismatch between the two input distributions.

\subsection{Weighted sums: A functional-to-geometric  principle}

A general log-concave density can be represented through its nested family of convex superlevel sets. Under convolution, the resulting density reflects the interactions among all pairs of these sets, rather than the contribution of any single level. The main challenge is therefore to understand how these geometric interactions collectively determine entropy growth. The functional-to-geometric transfer principle developed here provides a precise way to address this issue, which reduces the optimal entropy-increment problem for general log-concave distributions to a geometric optimization involving pairs of convex bodies and their Minkowski interpolations.

Fix weights $a,b>0$ and a R\'enyi entropy order $p>0$. Let $\Lambda_p(a,b)$ denote the smallest constant such that
$$
h_p(aX+bY)-h_p(X)\le \Lambda_p(a,b)d
$$
holds for every log-concave random vector $X$ in every dimension $d$, where $Y$ is an independent copy of $X$. Theorem~\ref{thm:weighted-transfer} gives an exact geometric characterization of this optimal constant in terms of convolution inequalities for indicator functions of convex bodies and their Minkowski interpolations. In this way, it identifies the geometric problem that governs the entropy growth of arbitrary log-concave distributions. At the Shannon order $p=1$, the characterization has a particularly striking consequence: The optimal dimension-independent rate $\Lambda_p(a,b)$ is unchanged if one restricts $X, Y$ to uniform random vectors on convex bodies. It may be worth to point out that this equality concerns the optimal rate over all dimensions, rather than asserting that uniform distributions are extremizers in each fixed dimension.

The geometric formulation of Theorem~\ref{thm:weighted-transfer} is built around the Minkowski interpolation of two convex bodies $A,B\subset\mathbb R^d$, defined by
$$
K_t=(1-t)A+tB,\qquad 0\le t\le1.
$$
It combines the convolution of their indicators, after the dilations corresponding to the weights $a$ and $b$, with the volumes of the complementary pair $K_t$ and $K_{1-t}$. The appearance of complementary interpolation is not accidental; it reflects a basic feature of log-concavity. Indeed, consider two superlevel sets of a log-concave density, corresponding to logarithmic levels $u$ and $v$. Log-concavity guarantees that their Minkowski interpolation $K_t$ lies in the superlevel set at logarithmic level $(1-t)u+tv$. At the same time, the complementary interpolation $K_{1-t}$ corresponds to the level $tu+(1-t)v$. The sum of these two levels is always $u+v$, independently of $t$. Thus, while the shapes of the two sets vary along the interpolation, the product of their associated density thresholds remains unchanged. This is precisely the balance needed to compare their convolution without introducing an additional loss from the density levels. The geometric inequality in Theorem~\ref{thm:weighted-transfer} captures this balance through the convolution profiles and volumes of complementary Minkowski interpolants.

The passage from geometric inequalities to general log-concave densities requires a further idea, since estimates obtained by decomposing a density into its superlevel sets may carry dimension-dependent losses. Here we exploit the tensorization of entropy increments: The entropy increment of a product of independent copies is the sum of the increments of its factors. Consequently, a preliminary estimate in dimension $d$ can be applied in dimension $kd$ by taking $k$ independent copies. Although the auxiliary losses may depend on the dimension, their contribution becomes negligible after taking $k$-th roots and letting $k$ tend to infinity. This removes the losses and recovers the optimal functional bound. In the reverse direction, we encode a family of Minkowski interpolants into the fibers of a higher-dimensional log-concave function. The resulting convolution retains the geometric profiles of the original bodies, allowing the functional inequality to recover the corresponding geometric bound.


\subsection{Min-entropy, geometric symmetry, and covering}
The min-entropy increment quantifies how much the peak of a density can decrease under convolution.  For uniform distributions on convex bodies, this analytic question has a natural geometric interpretation: The peak of the convolution is determined by the largest overlap between one body and a translate of the reflection of the other. In the case of two identical bodies, this leads to the \textit{K\"ovner--Besicovitch measure of symmetry}
$$
\Delta_{\rm KB}(K)=\sup_{z\in\mathbb R^d}\frac{|K\cap(z-K)|}{|K|}.
$$
This quantity was introduced by Gr\"unbaum \cite{Gru63} to measure the symmetry of convex bodies.  It also plays an important role in Hadwiger's covering problem, which asks for the smallest number $N(K)$ of translates of the interior of a convex body $K$ needed to cover the body $K$.

The connection between geometric symmetry and entropy growth is more than a correspondence between two analogous quantities. The functional-to-geometric transfer principle (Theorem~\ref{thm:weighted-transfer}) yields an exact equivalence between a dimension-uniform lower bound
$$
\Delta_{\rm KB}(K)\ge c^d
$$
for all convex bodies $K\subset\mathbb R^d$ and the corresponding upper bound
$$
h_\infty(X+Y)-h_\infty(X)\le d\log\frac{2}{c}
$$
for all i.i.d.\ log-concave random vectors $X,Y$ in every dimension. In particular, improving the geometric lower bound immediately improves the entropy increment estimate, and vice versa. We also establish a weighted extension of this correspondence by introducing a weighted measure of symmetry based on the intersection of differently dilated copies of $K$ (see Theorem~\ref{thm:weighted-KB-equivalence}).

To obtain a quantitative improvement of the classical bound $\Delta_{\rm KB}(K)\ge 2^{-d}$, we study the overlap function from two complementary viewpoints. For a convex body $K$, we define the normalized sum and difference overlap functions by
$$
F(z)=\frac{|K\cap(z-K)|}{|K|},
\qquad
G(z)=\frac{|K\cap(z+K)|}{|K|}.
$$
The function $F$ describes the overlap relevant to the sum $X+Y$, whereas $G$ describes the overlap of $K$ with its translate, which is more directly amenable to convex-geometric analysis. Although these functions have different geometric origins, they have the same first and second moments
$$
\int_{\mathbb R^d}F(z)\,dz=\int_{\mathbb R^d}G(z)\,dz,
\qquad
\int_{\mathbb R^d}F(z)^2\,dz=\int_{\mathbb R^d}G(z)^2\,dz.
$$
The advantage of working with $G$ is that its $d$-th root is concave on its support, which follows from the BMI. This additional structure yields a sharp lower bound for its second moment relative to its first moment. Combining the moment identities with the elementary observation that the supremum of a nonnegative function dominates the ratio of its second moment to its first moment, we obtain
$$
\Delta_{\rm KB}(K)
\ge
\frac{\int_{\mathbb R^d}F(z)^2\,dz}{\int_{\mathbb R^d}F(z)\,dz}
=
\frac{\int_{\mathbb R^d}G(z)^2\,dz}{\int_{\mathbb R^d}G(z)\,dz}
\ge
\frac{{2d \choose d}}{{3d \choose d}}
\ge \left(\frac{16}{27}\right)^d.
$$
As an immediate consequence, we obtain the improved min-entropy increment bound
$$
h_\infty(X+Y)-h_\infty(X)
\le d\log\frac{27}{8}
$$
for all i.i.d.\ log-concave random vectors in $\mathbb R^d$.

The second-moment estimate is sharp, with equality attained by simplices. It is noteworthy that we do not need to locate the point at which the sum-overlap function attains its maximum. Instead, we transfer its moment information to the difference overlap, whose concavity makes the required estimate accessible. This provides a relatively direct route from convexity to a uniform lower bound on geometric symmetry.

Finally, this geometric estimate has an application to Hadwiger's covering problem. The connection between the K\"ovner--Besicovitch measure of symmetry and covering numbers has been exploited in several previous works. Huang, Slomka, Tkocz, and Vritsiou \cite{HSTV22} used thin-shell estimates to obtain a subexponential improvement over the classical exponential bound. Subsequently, Campos, van Hintum, Morris, and Tiba \cite{CHMT24} related the measure of symmetry to the isotropic constant, obtaining a further exponential improvement through progress on Bourgain's slicing problem \cite{Bie26,KL25}. Our approach provides a different route: The second-moment estimate above gives a direct exponential lower bound on $\Delta_{\rm KB}(K)$, which, combined with the covering estimate established in \cite{CHMT24}, yields
$$
N(K)\le O(d\log d)
\left(\frac{27}{8}\right)^d.
$$
Thus, the same overlap inequality controls both the min-entropy growth of log-concave distributions and the covering complexity of convex bodies.


\subsection{Shannon entropy increments and Gaussian tilts}
Here, the main question is whether independent averaging necessarily produces a definite entropy loss. For simplicity, we consider equal weights. By the scaling property of entropy, the desired upper bound on $h(X+Y)-h(X)$ is equivalent to a lower bound on the entropy deficit
$$
h(X)-h\left(\frac{X+Y}{2}\right).
$$
Log-concavity implies that the entropy deficit is nonnegative. Indeed, write $f(x)=e^{-V(x)}$, with $V(x)$ convex, then 
$$
\mathbb E V\left(\frac{X+Y}{2}\right)
\leq \frac{\mathbb E V(X)+\mathbb E V(Y)}{2}=h(X).
$$
Consequently,
$$
h(X)-h\left(\frac{X+Y}{2}\right)
\geq \mathbb E V\left(\frac{X+Y}{2}\right)-h\left(\frac{X+Y}{2}\right)
=D_{\mathrm{KL}}\left(\frac{X+Y}{2}\,\Big\|\,X\right).
$$
Thus, the entropy deficit can be bounded from below by the relative entropy between the averaged distribution and the original one. The problem is reduced to quantifying how distinguishable these two distributions must be.

Our approach is based on Gaussian tilting, which provides a natural way to probe the concentration of a log-concave distribution. The desired entropy deficit is affine invariant. Hence, after an affine normalization, we may assume that $X$ is isotropic. For $t\geq0$, the Gaussian tilt $X_t$ has density
$$
f_t(x)=\frac{1}{Z(t)}
e^{-\frac{t|x|^2}{2}}f(x),
\qquad
Z(t)=\int_{\mathbb R^d}
e^{-\frac{t|x|^2}{2}}f(x)\,dx.
$$
Here, $X_0$ has the same distribution as $X$, while increasing $t$ progressively favors the region near the origin. 
The usefulness of this construction becomes apparent by comparing the law of $(X+Y)/2$ with the tilted law of $X_t$. Expanding the relative entropy and using its nonnegativity, we obtain
$$
D_{\mathrm{KL}}\left(\frac{X+Y}{2}\,\Big\|\,X\right)
\geq -\log Z(t)-\frac{td}{4}.
$$
Therefore, a lower bound on the entropy deficit reduces to an upper bound on the partition function. The challenge is to control how rapidly a log-concave distribution concentrates under Gaussian tilting.

This is where sharp moment estimates for log-concave distributions enter. Our first estimate combines the variance bound of Chen and Klartag \cite{CK26} with the uniform second-moment control along Gaussian tilts by Brazitikos and E. Milman \cite{BMil26}. Together, these estimates yield an effective upper bound on \(Z(t)\), leading to a strictly positive dimension-linear improvement over the elementary entropy bound (see Theorem~\ref{thm:Shannon-saving-short}). A further improvement is possible by exploiting more than the mean squared radius of the tilted distribution. In particular, we track both $\mathbb E|X_t|^2$ and $\log\det(\operatorname{Cov}(X_t))$. The first quantity describes the overall contraction of the distribution under the tilt, while the second records how its covariance volume changes. Controlling their interaction requires a refined variance estimate, which we obtain by a lifting argument involving uniform distributions on regular simplices. This additional information leads to a stronger lower bound on the entropy deficit (see Theorem~\ref{thm:Shannon-saving-refined}). In particular, for equal weights, we obtain
$$
h(X)-h\left(\frac{X+Y}{2}\right)\geq 0.0386061\,d,
$$
and equivalently,
$$
h(X+Y)-h(X)\leq d(\log 2-0.0386061).
$$
For general positive weights, the same method yields an explicit improvement depending on the balance between the two weights.

The underlying principle is that independent averaging forces a contraction that cannot be fully captured by the elementary log-concavity bound. Gaussian tilting makes this contraction quantitatively visible: The partition function measures the cost of concentrating the original distribution, while variance and covariance estimates control how that cost accumulates along the tilting procedure. In this way, probabilistic information about Gaussian tilts translates into a strict improvement in entropy growth.


\subsection{Entropy increments of weighted differences} 
The entropy increment problem for weighted differences of log-concave random vectors is closely connected to the Rogers–Shephard inequality for difference bodies. In the identically distributed setting, Madiman and Kontoyiannis \cite{MK18} formulated an entropic Rogers–Shephard inequality and obtained preliminary bounds. Subsequent work on R\'enyi entropy under log-concavity established further sharp estimates for certain ranges of the entropy order \cite{MT21}. More recently, Han, Zhan, Zhou, and Zhu \cite{HZZZ26} proved the sharp weighted Rogers–Shephard inequality for differences of independent copies of a log-concave random vector for every order $1\le p\le\infty$.

A natural question is whether such inequalities extend to two independent but not necessarily identically distributed inputs. A fundamental obstruction arises here: The individual entropies of the two distributions do not describe how well they are aligned. In fact, even two centered Gaussian distributions with the same R\'enyi entropies can have covariance matrices with increasingly different anisotropies, causing the entropy of their difference to become arbitrarily large. Therefore, any sharp inequality for non-matching inputs must account for information beyond their individual entropies.

We capture this additional information through a translation-invariant mismatch functional. Let $f$ and $g$ be the densities of two independent log-concave random vectors, and let $\alpha,\beta>0$ with $\alpha+\beta=1$. Define
$$
J(z)=\int_{\mathbb R^d}
f(x)^\beta g(x+z)^\alpha\,dx,
\qquad
J_*=\sup_{z\in\mathbb R^d}J(z).
$$
By H\"older's inequality, $0<J_*\le1$, and equality $J_*=1$ holds precisely when the two densities agree almost everywhere after a translation. Moreover, $-\log J(z)$ is a weighted R\'enyi divergence between $f$ and a translate of $g$. Consequently, $J_*$ measures the best possible overlap of the two input distributions after allowing for a translation, while $-\log J_*$ quantifies their irreducible mismatch. In particular, the correction vanishes exactly when the two distributions agree up to translation.

Our main result shows that this mismatch functional provides precisely the correction needed for a sharp inequality. For independent log-concave random vectors $X$ and $Y$ with densities $f$ and $g$, respectively, Theorem~\ref{thm:BK-diff-sharp} establishes
$$
h_p(\alpha X-\beta Y)\le\alpha h_p(X)+\beta h_p(Y)-\log J_*,\qquad 1\le p\le\infty.
$$
The inequality is sharp: Equality is attained by products of one-sided exponential distributions with suitable rates. When the two input distributions agree up to translation, the mismatch term disappears, and the result recovers the sharp inequality for identically distributed inputs.

The proof is based on a log-concave interpolation that connects the overlap of the two input densities with the density of their weighted difference. The interpolation is designed so that log-concavity is preserved while the powers of the two densities evolve in a balanced way. Its initial value is the overlap functional $J(z)$, whereas its terminal value is the density of the weighted difference, up to translation. Integrating the resulting pointwise inequality and optimizing over translations yields the stated entropy bound. This
approach extends the interpolation method used for log-affine densities by Han, Zhan, Zhou, and Zhu \cite{HZZZ26} to general log-concave densities, without requiring an exponential lifting argument.

Finally, the necessity of the mismatch penalty is illustrated by a pair of centered Gaussian distributions in $\mathbb R^2$ with reciprocal anisotropic covariance matrices. Their individual R\'enyi entropies remain fixed, while the entropy of their difference tends to infinity as the anisotropy increases. In this example, $J_*$ tends to zero at precisely the rate needed to account for this growth. Thus, the mismatch term is not merely a technical addition: it captures an essential feature of the interaction between two different input
distributions.

\subsection{Organization of the paper}

Section~\ref{sec:weighted geo-func transfer} develops the functional-to-geometric transfer principle for weighted sums. Section~\ref{sec:weighted-min-entropy} studies the min-entropy increment, the weighted K\"ovner--Besicovitch measure of symmetry, and the application to Hadwiger's covering problem.  Section~\ref{sec:Shannon order} proves the Shannon entropy improvements by Gaussian tilting.  Finally, Section~\ref{sec:BK-weighted-difference} establishes the sharp weighted difference inequality and explains the role of the mismatch functional.


\section{Functional-to-geometric transfer for weighted sums}\label{sec:weighted geo-func transfer}

Let $a,b>0$ be two  positive weights. Let $X, Y$ be independent copies of a log-concave random vector with density $f$ on $\R^d$. Our goal is to give a geometric characterization of the optimal R\'enyi entropy increment  $h_p(aX+bY)-h_p(X)$ over log-concave distributions in all dimensions. Such a characterization enables us to establish in subsequent sections improved bounds on the R\'enyi entropy increments of weighted log-concave sums.

\subsection{The functional-to-geometric transfer theorem}

For $0<p\le\infty$, we define the optimal R\'enyi entropy increment rate $\Lambda_{p}(a, b)$ by
\begin{equation}\label{eq:ent-rate}
\Lambda_{p}(a, b):=\sup_{d, X}\frac{h_p(aX+bY)-h_p(X)}{d},
\end{equation}
where the supremum is taken over integers $d\ge 1$ and log-concave random vectors $X$ in $\R^d$. Let $K\subset\R^d$ be a convex body. Let $U_K$ and $V_k$ denote independent random vectors uniformly distributed on $K$. Analogous to \eqref{eq:ent-rate}, we define
\begin{equation}\label{eq:ent-rate-uniform}
\Lambda_{p}^{\text{unif}}(a, b):=\sup_{d, K}\frac{h_p(aU_K+bU_K)-\log|K|}{d},
\end{equation}
where the supremum is taken over integers $d\ge1$ and convex bodies $K\subset\R^d$. The relationship between $\Lambda_{p}(a, b)$ and $\Lambda_{p}^{\text{unif}}(a, b)$ will be established in Section \ref{subsec:weighted-shannon-transfer}.

Let $f$ be an integrable log-concave function on $\R^d$. For $\lambda>0$, the mass-preserving dilation $D_\lambda f$ is defined by
\begin{equation}\label{eq:dilation}
D_\lambda f(x):=\lambda^{-d}f(x/\lambda).
\end{equation}
Fix $a, b>0$. For $0<p\le\infty$, $p\ne 1$, we define
\begin{equation}\label{eq:weighted p-KB}
R_p(f):=\frac{\|D_af*D_bf\|_p}{\|f\|_1\|f\|_p}.
\end{equation}
One can check that $R_p(f)$ is translation and scaling invariant, namely, $R_p(f)=R_p(f_c)$, where $f_c(x):=f(x+c)$, and $R_p(\alpha f)=R_p(f)$ for $\alpha\ne 0$. If $X$ has density $f/\|f\|_1$, the density of $aX+bY$ is $(D_af*D_bf)/\|f\|_1^2$. Then we have
\begin{equation}\label{eq:entropy-identity}
 h_p(aX+bY)-h_p(X)=\frac{p}{1-p}\log R_p(f).
\end{equation}

For $0\le t\le1$ and convex bodies $A,B\subset\R^d$, 
we write
$K_t:=(1-t)A+tB$ for their interpolation. For $s,t\in[0,1]$ and $x\in\R^d$,
we write
\begin{equation}\label{eq:phi}
\phi_{s,t}(x)=(D_a\mathbf1_{K_s}*D_b\mathbf1_{K_t})(x), \qquad
\Phi_p(s,t)=\|\phi_{s,t}\|_p.
\end{equation}
The main result of Section \ref{sec:weighted geo-func transfer} is the following  functional-to-geometric transfer theorem for weighted sums of log-concave random vectors. 

\begin{thm}\label{thm:weighted-transfer}
Fix $a,b>0$. Set $\kappa_p=p/(1-p)$ for $0<p< \infty$, $p\ne 1$, and set $\kappa_\infty=-1$.
\begin{enumerate}
\item For $0<p\le\infty$, $p\ne1$, we define
\begin{equation}\label{eq:weighted-upper-profile}
 Q_p(A,B)=
 \begin{cases}
 \displaystyle
 \frac{\Phi_p(0,1)}{\sup_{0\le t\le1}|K_{1-t}|^{1/p}\,|K_t|}, &0<p<1,\\[16pt]
 \displaystyle
 \frac{\sup_{0\le t\le1}\Phi_p(t,1-t)}{|A|^{1/p}\,|B|}, &1<p\le\infty .
 \end{cases}
\end{equation}
Here, $1/p=0$ when $p=\infty$. Then 
\begin{equation}\label{eq:weighted-exact-transfer}
\Lambda_p(a, b)=\sup_{d, A, B}\,\frac{\kappa_p}{d}\log Q_p(A,B).
\end{equation}
Here, the supremum is taken over integers $d\ge1$ and convex bodies $A, B\subset\R^d$. 

\item For $p=1$, we have
\begin{equation}\label{eq:weighted-shannon-transfer}
\Lambda_1(a, b)=\Lambda_1^{\textup{\text{unif}}}(a, b).
\end{equation}
\end{enumerate}
\end{thm}

Theorem \ref{thm:weighted-transfer} is covered by the results in subsequent subsections. More precisely, the two cases $0<p<1$ and $1<p\le\infty$ are reformulated in equivalent forms in Propositions \ref{prop:weighted-trasfer-p<1} and \ref{prop:weighted-trasfer-p>1}, respectively. The case $p=1$ is covered by Proposition \ref{prop:weighted-rate-comparison}.

\subsection{Preliminaries}
Here, we establish some preliminary results, which are needed in subsequent subsections. 
\begin{lem}\label{lem:affine-bound}
Let $\varphi: [0,1]^2\to (0, \infty)$ be a log-concave function. Then there exists a constant $c$ such that, for all $0\le s, t\le 1$, it holds 
\begin{equation}\label{eq:affine-bound}
\varphi(s,t)\le e^{c(s+t-1)}\sup_{0\le u\le1}\varphi(u,1-u).
\end{equation}
\end{lem}

\begin{proof}
For $v\in[0,2]$, we define
$$
L(v)=\sup\{\log \varphi(s,t):0\le s,t\le1,\ s+t=v\}.
$$
Using the log-concavity of $\varphi$, one can verify that $L$ is concave. Since $1$ is an interior point of $[0, 2]$, the finite concave function $L$ has a supporting line there. We choose $c$ as its slope so that $L(v)\le L(1)+c(v-1)$ for all $v\in[0, 2]$. Then exponentiation gives \eqref{eq:affine-bound}.
\end{proof}

\begin{lem}\label{lem:logconcave-psi}
For $0<p\le\infty$, the function $\Phi_p(s, t)$ defined in \eqref{eq:phi} is log-concave. 
\end{lem}

\begin{proof}
By definition, we have
\begin{equation}\label{eq:phi-int}
\phi_{s,t}(z)=(ab)^{-d}\int_{\R^d}\mathbf1_{K_s}(y/a)\,\mathbf1_{K_t}((z-y)/b)\,dy .
\end{equation}
One can check that $(1-\lambda)K_{t_0}+\lambda K_{t_1}\subseteq K_{(1-\lambda)t_0+\lambda t_1}$ for any $0\le t_0, t_1\le 1$ and $0\le \lambda\le 1$. This implies that the set $\{(x,t):0\le t\le1,\ x\in K_t\}$ is convex. The integrand in \eqref{eq:phi-int} is therefore jointly log-concave in $(y,z,s,t)$. Pr\'ekopa-Leindler's inequality then gives the log-concavity of $\phi_{s,t}(z)$ in $(z,s,t)$, and hence of $\phi_{s,t}(z)^p$ for finite $p>0$. The log-concavity of $\Phi_p$ follows from Pr\'ekopa-Leindler's inequality applied to $\phi_{s,t}(z)^p$. 

For $p=\infty$, the joint log-concavity of $\phi_{s,t}(z)$ in $(s,t,z)$
gives the result directly. Indeed, fix $(s_0,t_0)$ and $(s_1,t_1)$,
and let $0<\lambda<1$. For any $z_0,z_1$, write
$s_\lambda=(1-\lambda)s_0+\lambda s_1$,
$t_\lambda=(1-\lambda)t_0+\lambda t_1$, and
$z_\lambda=(1-\lambda)z_0+\lambda z_1$. Then
$$
\phi_{s_\lambda,t_\lambda}(z_\lambda)
\ge
\phi_{s_0,t_0}(z_0)^{1-\lambda}\,
\phi_{s_1,t_1}(z_1)^\lambda.
$$
Taking the supremum over $z_0,z_1$, and using
$\sup_z\phi_{s,t}(z)=\Phi_\infty(s,t)$, we have
$$
\Phi_\infty(s_\lambda,t_\lambda)
\ge
\Phi_\infty(s_0,t_0)^{1-\lambda}\,
\Phi_\infty(s_1,t_1)^\lambda.
$$
\end{proof}

\begin{lem}\label{lem:tensorization}
Let $f$ and $g$ be integrable log-concave functions on $\R^{d_1}$ and $\R^{d_2}$, respectively. Write $(f\otimes g)(x, y)=f(x)g(y)$ for $x\in \R^{d_1}, y\in\R^{d_2}$. Then 
$$
R_p(f\otimes g)=R_p(f)R_p(g).
$$
Here, $R_p(f)$ is defined by \eqref{eq:weighted p-KB}. 
\end{lem}

\begin{proof}
By definition, we have
$$
R_p(f\otimes g)=\frac{\|D_a(f\otimes g)\ast D_b(f\otimes g)\|_p}{\|f\otimes g\|_1\,\|f\otimes g\|_p}.
$$
Simply following from their definitions, dilation and tensorization commute, namely,
$$
D_\lambda(f\otimes g)=D_\lambda f\otimes D_\lambda g.
$$
Combined with Tonelli's theorem, we have
\begin{align*}
\|D_a(f\otimes g)\ast D_b(f\otimes g)\|_p &= \|(D_a f\otimes D_a g)\ast (D_b f\otimes D_b g)\|_p\\
&= \|(D_af\ast D_bf)\otimes (D_ag\ast D_bg)\|_p\\
&= \|D_af\ast D_bf\|_p\, \|D_ag\ast D_bg\|_p.
\end{align*}
Also,
$$
\|f\otimes g\|_p=\|f\|_p\|g\|_p, \qquad 0<p\le\infty.
$$
Putting these together gives the desired tensorization identity.
\end{proof}

\subsection{R\'enyi order $1< p\le \infty$}\label{subsec:p>1}
In this case, $\kappa_p=p/(1-p)<0$, and the functional-to-geometric transfer identity \eqref{eq:weighted-exact-transfer} is equivalent to the following statement.

\begin{prop}\label{prop:weighted-trasfer-p>1}
Fix $a, b, \gamma>0$. The following assertions are equivalent.
\begin{enumerate}
\item For every integer $d\ge 1$ and every integrable log-concave function $f$ on $\R^d$,
\begin{equation}\label{eq:weighted-func-lower-bound}
 \|D_af*D_bf\|_p\ge \gamma^d\|f\|_1\|f\|_p.
\end{equation}
Here, $D_af, \,D_bf$ are defined in \eqref{eq:dilation}.
\item For every integer $d\ge 1$ and every pair of convex bodies $A, B\subset\R^d$, 
\begin{equation}\label{eq:weighted-geo-lower-bound}
\sup_{0\le t\le1}\Phi_p(t,1-t)\ge \gamma^d|A|^{1/p}\,|B|.
\end{equation}
Here, $1/p=0$ when $p=\infty$, and $\Phi_p$ is given by \eqref{eq:phi}.
\end{enumerate}
\end{prop}

\begin{proof}
For $1<p\le\infty$, we write
\begin{equation}\label{eq:mp}
M_p=\sup_{0\le t\le1}\Phi_p(t,1-t)=\sup_{0\le t\le 1}\|D_a\mathbf1_{K_t}*D_b\mathbf1_{K_{1-t}}\|_p.
\end{equation}

\textbf{Geometric to functional: $\eqref{eq:weighted-geo-lower-bound}\Rightarrow \eqref{eq:weighted-func-lower-bound}$.} Observing inequality \eqref{eq:weighted-func-lower-bound} is invariant under translation and multiplication of $f$ by a non-zero constant, we may therefore assume that $f(0)=\|f\|_\infty=1$. For $u>0$ and $1\le p<\infty$, we define
\begin{equation}\label{eq:psi}
E_u=\left\{x\in\R^d :f(x)\ge e^{-u}\right\}, \qquad \psi_p(u)=e^{-pu}|E_u|.
\end{equation}
The sets $E_u$ are nested convex bodies. 
For given $u,v>0$, we write $A=E_u, \,B=E_v$. Recall $K_t=(1-t)A+tB$.
The log-concavity of $f$ implies that
$$
K_t \subseteq E_{(1-t)u+tv}, \qquad  K_{1-t} \subseteq E_{tu+(1-t)v},
$$
which, combined with \eqref{eq:psi}, yields
$$
f \ge e^{-(1-t)u-tv}\mathbf1_{K_t}, \qquad f\ge e^{-tu-(1-t)v}\mathbf1_{K_{1-t}}.
$$
Therefore, we have the pointwise bound
$$
D_af*D_bf\ge e^{-(u+v)}D_a\mathbf1_{K_t}*D_b\mathbf1_{K_{1-t}}.
$$
Combined with the geometric hypothesis \eqref{eq:weighted-geo-lower-bound}, we obtain for $1<p\le\infty$ that
$$
\|D_af*D_bf\|_p\ge e^{-(u+v)}M_p\ge \gamma^d\cdot e^{-v}|E_v|\cdot e^{-u}|E_u|^{1/p}.
$$
Taking the supremum over $u, v>0$ and using the definition of $\psi_p(u)$ in \eqref{eq:psi}, we obtain
\begin{equation}\label{eq:weighted-func-lower-bound-a}
\|D_af*D_bf\|_p\ge
\begin{cases}
 \displaystyle
\gamma^d\left(\sup_{v>0}\psi_1(v)\right)\left(\sup_{u>0}\psi_p(u)\right)^{1/p}, & 1<p<\infty\\[16pt]
 \displaystyle
\gamma^d\left(\sup_{v>0}\psi_1(v)\right), & p=\infty.
\end{cases}
\end{equation}
Next we give an upper bound of $\|f\|_p$ for $1\le p<\infty$ in terms of $\sup_{u>0}\psi_p(u)$. By the layer cake representation and Tonelli's theorem,
\begin{equation}\label{eq:p-layer}
f(x)=\int_0^\infty e^{-u}\mathbf1_{E_u}(x)du, \qquad \|f\|_p^p=p\int_0^\infty \psi_p(u)du.
\end{equation}
Set $T=2d/p$. For $u\ge T$ and $x\in E_u$, log-concavity and $f(0)=1$ give
$$
f((T/u)x)\ge f(x)^{T/u} f(0)^{1-T/u}\ge e^{-T}.
$$
This yields that $E_u\subseteq (u/T)E_T$. For $u\ge T$, we thus obtain
$$
\psi_{p}(u)=e^{-pu}|E_u|\le e^{-pu}(u/T)^d|E_T|=\psi_{p}(T)\cdot e^{-p(u-T)}(u/T)^d\le \psi_{p}(T)e^{-p(u-T)/2}.
$$
The last inequality follows from $\log (u/T)\le (u-T)/T$ and our choice of $T=2d/p$. Invoke the representation of $\|f\|_p^p$ in \eqref{eq:p-layer}. We obtain
\begin{align*}
\|f\|_p^p &\le pT\left(\sup_{0<u<T}\psi_{p}(u)\right) +p\psi_{p}(T)\int_T^\infty e^{-p(u-T)/2}d u\le (2d+2)\left(\sup_{u>0}\psi_{p}(u)\right).
\end{align*}
Combined with \eqref{eq:weighted-func-lower-bound-a} and the hypothesis $\|f\|_\infty=1$, we obtain the unified lower bound 
\begin{equation*}\label{eq:weighted-func-lower-bound-b}
\|D_af*D_bf\|_p\ge\frac{\gamma^d\,\|f\|_1\|f\|_p}{(2d+2)^{1+1/p}}.
\end{equation*}
Take the $k$-tensor $f^{\otimes k}(x_1,\ldots,x_k)=\prod_{i=1}^k f(x_i)$, which is an integrable log-concave function on $\R^{kd}$. The preceding inequality applied to $f^{\otimes k}$ and Lemma \ref{lem:tensorization} give
$$
\|D_af*D_bf\|_p^k=\|D_af^{\otimes k}*D_bf^{\otimes k}\|_p\ge\frac{\gamma^{kd}\,\|f\|_1^k\|f\|_p^k}{(2kd+2)^{1+1/p}}.
$$
Taking $k$-th roots and letting $k\to\infty$ proves \eqref{eq:weighted-func-lower-bound}.

\textbf{Functional to geometric: $\eqref{eq:weighted-func-lower-bound} \Rightarrow \eqref{eq:weighted-geo-lower-bound}$.} Observing inequality \eqref{eq:weighted-geo-lower-bound} is invariant under translations of $A$ and $B$, we may therefore assume that 0 is an interior point of both $A$ and $B$. By Lemmas \ref{lem:logconcave-psi} and \ref{lem:affine-bound},  there is a constant $c$ such that
\begin{equation}\label{eq:weighted-high-slope}
\Phi_p(s,t)\le M_p e^{c(s+t-1)}.
\end{equation}
Here, $M_p$ is defined in \eqref{eq:mp}. For integer $m\ge1$, we write $K_t^{\times m}$ for the Cartesian product of $m$ copies of $K_t$. We define
$$
f_m(x)=\int_0^1 e^{-cmt}\mathbf1_{K_t^{\times m}}(x)\,dt, \qquad x\in \R^{md}.
$$
The set of $(x_1,\ldots,x_m,t)$ with all $x_i\in K_t$ and $0\le t\le1$
is convex. Its indicator function times $e^{-cmt}$ is jointly log-concave in $(x, t)$. Then
Pr\'ekopa-Leindler's inequality gives the log-concavity of $f_m$. Invoke $\phi_{s, t}$ defined in \eqref{eq:phi}. We have
$$
(D_af_m\ast D_bf_m)(x)=\int_0^1\int_0^1 e^{-cm(s+t)}\prod_{i=1}^m\phi_{s, t}(x_i)dsdt.
$$
Tonelli's theorem, Minkowski's integral inequality and \eqref{eq:weighted-high-slope} yield
\begin{align}\label{eq:func-upper}
\|D_af_m*D_bf_m\|_p &\le \int_0^1\!\int_0^1 e^{-cm(s+t)}\Phi_p(s,t)^m\,ds\,dt\notag\\
 &\le M_p^m\int_0^1\!\int_0^1e^{-cm(s+t)}e^{cm(s+t-1)}\,ds\,dt= e^{-cm}M_p^m .
\end{align}
For $p=\infty$, the first inequality follows by taking the pointwise
supremum inside the integral. For $0<\delta<1/2$, note $(1-\delta)A\subseteq K_t$ when $0\le t\le\delta$, and $(1-\delta)B\subseteq K_t$ when $1-\delta\le t\le1$. Then we have
\begin{align}
\|f_m\|_p & \ge \left\|\int_0^\delta e^{-cmt}\mathbf1_{((1-\delta)A)^{\times m}}(x)\,dt\right\|_p
\ge\delta e^{-m|c|\delta}(1-\delta)^{md/p}|A|^{m/p},\label{eq:p-norm}\\
\|f_m\|_1&\ge\left\|\int_{1-\delta}^1 e^{-cmt}\mathbf1_{((1-\delta)B)^{\times m}}(x)\,dt\right\|_1 \ge\delta e^{-m(c+|c|\delta)}(1-\delta)^{md}|B|^m.\label{eq:1-norm}
 \end{align}
The first estimate also holds at $p=\infty$. Apply \eqref{eq:weighted-func-lower-bound} in dimension $md$ and substitute corresponding bounds \eqref{eq:func-upper}, \eqref{eq:p-norm}, \eqref{eq:1-norm}. We obtain
$$
M_p^m\ge \gamma^{md}\delta^2e^{-2|c|m\delta}(1-\delta)^{md(1+1/p)}|B|^m|A|^{m/p}.
$$
Taking $m$-th roots gives
$$
M_p\ge \gamma^d\delta^{2/m} e^{-2|c|\delta}(1-\delta)^{d(1+1/p)}|B|\,|A|^{1/p}.
$$
We first let $m\to\infty$ with $\delta$ fixed, then let $\delta\to 0$. This gives \eqref{eq:weighted-geo-lower-bound}.
\end{proof}

\subsection{R\'enyi order $0<p<1$}\label{subsec:0<p<1}
In this case, $\kappa_p=p/(1-p)>0$, and the functional-to-geometric transfer identity \eqref{eq:weighted-exact-transfer} is equivalent to the following statement. 

\begin{prop}\label{prop:weighted-trasfer-p<1}
Fix $a, b, \gamma>0$. The following assertions are equivalent.
\begin{enumerate}
\item For every integer $d\ge 1$ and every integrable log-concave function $f$ on $\R^d$,
\begin{equation}\label{eq:weighted-func-upper-bound}
 \|D_af*D_bf\|_p\le \gamma^d\|f\|_1\|f\|_p.
\end{equation}
Here, $D_af, \,D_bf$ are defined in \eqref{eq:dilation}.
\item For every integer $d\ge 1$ and every pair of convex bodies $A, B\subset\R^d$, 
\begin{equation}\label{eq:weighted-geo-upper-bound}
\|D_a\mathbf1_A*D_b\mathbf1_B\|_p\le \gamma^d\sup_{0\le t\le 1}|K_t||K_{1-t}|^{1/p}.
\end{equation}
Here, $K_t=(1-t)A+tB$ and $K_{1-t}=tA+(1-t)B$.
\end{enumerate}
\end{prop}

\begin{proof}
We write
\begin{equation}\label{eq:h-v}
\mathcal H_p(A,B)=\|D_a\mathbf1_A*D_b\mathbf1_B\|_p,\qquad
\Pi_p(A,B)=\sup_{0\le t\le1}|K_t|\,|K_{1-t}|^{1/p}.
\end{equation}

\textbf{Geometric to functional: $\eqref{eq:weighted-geo-upper-bound}\Rightarrow\eqref{eq:weighted-func-upper-bound}$.} Observing  \eqref{eq:weighted-func-upper-bound} is invariant under translation and multiplication of $f$ by a non-zeor constant, we may assume $f(0)=\|f\|_\infty=1$. For $u>0$, we define
\begin{equation}\label{eq:level set}
E_u=\left\{x\in\R^d :f(x)\ge e^{-u}\right\}.
\end{equation}
The sets $E_u$ are nested convex bodies. For given $u,v>0$, we write $A=E_u, \,B=E_v$. The log-concavity of $f$ implies
$$
K_t \subseteq E_{(1-t)u+tv}, \qquad  K_{1-t} \subseteq E_{tu+(1-t)v},
$$
which, combined with \eqref{eq:level set}, yields
$$
f \ge e^{-(1-t)u-tv}\mathbf1_{K_t}, \qquad f\ge e^{-tu-(1-t)v}\mathbf1_{K_{1-t}}.
$$
Therefore, we have 
$$
\|f\|_1\ge e^{-(1-t)u-tv}|K_t|,\qquad
\|f\|_p\ge e^{-tu-(1-t)v}|K_{1-t}|^{1/p}.
$$
Multiply the norm bounds, maximize over $t$, and apply the geometric hypothesis \eqref{eq:weighted-geo-upper-bound} to obtain
\begin{equation}\label{eq:pari-level-bound}
e^{-u-v}\mathcal H_p(E_u,E_v)\le \gamma^d\|f\|_1\|f\|_p .
\end{equation}
By the layer representation of $f$ and the monotonicity of $E_u$, we have
$$
f(x)=\int_0^\infty e^{-u}\mathbf1_{E_u}(x)\,du\le \sum_{i\ge1} e^{1-i}\mathbf1_{E_i}(x).
$$
Therefore, we have
\begin{align}\label{eq:weighted-func-upper-bound-a}
\|D_a f*D_b f\|_p^p &\le\int_{\R^d} \left(\sum_{i, j\ge 1}e^{2-i-j}D_a\mathbf1_{E_i}\ast D_b\mathbf1_{E_j}\right)^pdx\notag\\
&\le \int_{\R^d}\sum_{i, j\ge 1}\left(e^{2-i-j}D_a\mathbf1_{E_i}\ast D_b\mathbf1_{E_j}\right)^pdx\notag\\
&=e^{2p}\sum_{i,j\ge1}\left(e^{-i-j}\mathcal H_p(E_i,E_j)\right)^p.
\end{align}
We need refined estimates for the summands in \eqref{eq:weighted-func-upper-bound-a}. We introduce the notations
\begin{align*}
\ell_p &=1+1/p, \hspace{30.5mm} T=\lceil 2d\ell_p\rceil,\\
i_T &=\min\{i, T\}, \hspace{25.5mm} j_T=\min\{j, T\},\\
s_{i, j} &=(i-i_T)+(j-j_T), \qquad \lambda_{i, j}=\max\{i/i_T, j/j_T\}.
\end{align*}
One can verify that $\lambda_{i, j}\le 1+s_{i, j}/T$, which gives
\begin{equation}\label{eq:aux-ineq}
d\ell_p\log \lambda_{i, j}\le s_{i, j}/2.
\end{equation}
The log-concavity of $f$ implies that
\begin{align}\label{eq:inclusion}
E_i &\subseteq (i/i_T)E_{i_T}\subseteq \lambda_{i, j}E_{i_T}, \qquad E_j\subseteq (j/j_T)E_{j_T}\subseteq \lambda_{i, j}E_{j_T}.
\end{align}
A change of variables in the convolution gives
\begin{align}\label{eq:scaling}
(D_a\mathbf1_{\lambda_{i, j}A}*D_b\mathbf1_{\lambda_{i, j}B})(z)
&=\lambda_{i, j}^d(D_a\mathbf1_A*D_b\mathbf1_B)(z/\lambda_{i, j}),\notag\\
\mathcal H_p(\lambda_{i, j}A,\lambda_{i, j}B) &=\lambda_{i, j}^{d\ell_p}\mathcal H_p(A,B).
\end{align}
Using the inclusion inequality \eqref{eq:inclusion}, the scaling identity \eqref{eq:scaling}, and inequalities \eqref{eq:pari-level-bound} and \eqref{eq:aux-ineq}, we obtain
\begin{align*}
e^{-i-j}\mathcal H_p(E_i,E_j) 
&\le e^{-i-j}\mathcal H_p(\lambda_{i, j}E_{i_T},\lambda_{i, j}E_{j_T})\\
&=e^{-i-j}\lambda_{i, j}^{d\ell_p}\mathcal H_p(E_{i_T}, E_{j_T})\\
&=e^{-s_{i, j}}\lambda_{i, j}^{d\ell_p}\cdot e^{-i_T-j_T}\mathcal H_p(E_{i_T},E_{j_T})\\
&\le e^{-s_{i, j}/2}\gamma^d\|f\|_1\|f\|_p.
\end{align*}
Substitute this bound into \eqref{eq:weighted-func-upper-bound-a} to obtain
\begin{align}\label{eq:weighted-func-upper-bound-b}
\|D_a f*D_b f\|_p 
&\le e^2\gamma^d\|f\|_1\|f\|_p\left(\sum_{i, j\ge 1}e^{-ps_{i, j}/2}\right)^{1/p}\notag\\
&\le e^2\left(T+\frac{1}{e^{p/2}-1}\right)^{2/p}\gamma^d\|f\|_1\|f\|_p. 
\end{align}
The $k$-tensor $f^{\otimes k}(x_1,\ldots,x_k)=\prod_{i=1}^k f(x_i)$ is an integrable log-concave function on $\R^{kd}$. Apply \eqref{eq:weighted-func-upper-bound-b} to $f^{\otimes k}$ and use the tensorization Lemma \ref{lem:tensorization} to obtain
$$
\|D_af*D_bf\|_p^k=\|D_af^{\otimes k}*D_bf^{\otimes k}\|_p\le e^2\left(\lceil 2kd\ell_p\rceil+\frac{1}{e^{p/2}-1}\right)^{2/p}\gamma^{kd}\|f\|_1^k\|f\|_p^k.
$$
Taking $k$-th roots and letting $k\to\infty$ proves \eqref{eq:weighted-func-upper-bound}.

\textbf{Functional to geometric: $\eqref{eq:weighted-func-upper-bound}\Rightarrow \eqref{eq:weighted-geo-upper-bound}$.}
Suppose \eqref{eq:weighted-func-upper-bound} holds for integrable log-concave functions in every dimension. Fix convex bodies $A,B\subset\R^d$. Our goal is 
$$
\mathcal H_p(A,B)\le\gamma^d \Pi_p(A,B).
$$
Here, $\mathcal H_p(A,B)$ and $\Pi_p(A,B)$ are defined in \eqref{eq:h-v}. The preceding inequality is invariant under translations of $A$ and $B$. Therefore, we may assume that both $A$ and $B$ contain 0 as an interior point. 

Using the Brunn-Minkowski inequality, one can verify the log-concavity of $t\mapsto |K_t|$. Therefore, $\varphi(s,t)=|K_s|\,|K_t|^{1/p}$ is log-concave for $0\le s, t\le 1$. 
By Lemma~\ref{lem:affine-bound}, there exists a constant $c$ such that
$$
\big(e^{-cs}|K_s|\big)\big(e^{-ct}|K_t|^{1/p}\big)\le e^{-c}\Pi_p(A,B).
$$
The definition of $\Pi_p(A,B)$ implies that equality holds for some pair $(s,1-s)$. Since $s, t$ vary independently, it follows that
\begin{equation}\label{eq:vp-identity}
\left(\sup_{0\le s\le1}e^{-cs}|K_s|\right)
\left(\sup_{0\le t\le1}e^{-ct}|K_t|^{1/p}\right)=e^{-c}\Pi_p(A,B).
\end{equation}
For integer $m\ge1$, we write $K_t^{\times m}$ for the Cartesian product of $m$
copies of $K_t$. We define 
\begin{equation}\label{eq:F-m}
F_m(x,t)=e^{-cmt}\mathbf1_{[0, 1]}(t)\mathbf1_{K_t^{\times m}}(x).
\end{equation}
Clearly, $F_m$ is a log-affine function supported on the convex body $K_t^{\times m}\times [0, 1]$. We have
\begin{align*}
\|F_m\|_1 &=\int_0^1\big(e^{-cs}|K_s|\big)^m\,ds\le\left(\sup_{0\le s\le1}e^{-cs}|K_s|\right)^m,\\
\|F_m\|_p^p &=\int_0^1\big(e^{-ct}|K_t|^{1/p}\big)^{mp}\,dt\le \left(\sup_{0\le t\le1}e^{-ct}|K_t|^{1/p}\right)^{mp}.
\end{align*}
These norm bounds and identity \eqref{eq:vp-identity} yield
\begin{equation}\label{eq:vp-lower-bound}
\|F_m\|_1\|F_m\|_p\le \big(e^{-c}\Pi_p(A,B)\big)^m.
\end{equation}

Fix $0<\delta<1/2$. Write $I=[0, \delta]$ and $J=[1-\delta, 1]$. For $s\in I$ and $t\in J$, we have the inclusion $(1-\delta)A\subseteq K_s$ and $(1-\delta)B\subseteq K_t$. Therefore, in the notation of \eqref{eq:phi}, we have
\begin{equation}\label{eq:phi-lower-bound}
\phi_{s,t}(z)=D_a\mathbf1_{K_s}*D_b\mathbf1_{K_t}(z)\ge D_a\mathbf1_{(1-\delta)A}*D_b\mathbf1_{(1-\delta)B}(z):=\psi_\delta(z).
\end{equation}
Invoke $F_m$ defined in \eqref{eq:F-m}. Set $t=(r-as)/b$. The convolution formula and Tonelli's theorem give
$$
(D_aF_m*D_bF_m)(x,r)=\frac1b\int_{\{s\in[0,1]:\,0\le r-as\le b\}}e^{-cm(s+t)}\prod_{i=1}^m\phi_{s,t}(x_i)\,ds .
$$
Restrict to $s\in I$ and $t\in J$. We have $|s+t-1|\le\delta$, so that $e^{-mc(s+t)}\ge e^{-m(c+|c|\delta)}$. Combined with \eqref{eq:phi-lower-bound}, we have
\begin{align}\label{eq:conv-pointwise-lower}
(D_aF_m*D_bF_m)(x,r) &\ge e^{-m(c+|c|\delta)}\prod_{i=1}^m\psi_\delta(x_i)\cdot \frac1b\int_I\mathbf1_J\!\left(\frac{r-as}{b}\right)ds\notag\\
&=e^{-m(c+|c|\delta)}\prod_{i=1}^m\psi_\delta(x_i)\cdot (D_a\mathbf1_I*D_b\mathbf1_J)(r).
\end{align}
It is clear that $D_a\mathbf1_I*D_b\mathbf1_J$ is a bounded function with compact support. Therefore, its norm $\|D_a\mathbf1_I*D_b\mathbf1_J\|_p$ is finite, positive and independent of $m$. The change of variables as in \eqref{eq:scaling} gives $\|\psi_\delta\|_p=(1-\delta)^{d\ell_p}\mathcal H_p(A,B)$, where $\ell_p=1+1/p$. These, together with \eqref{eq:conv-pointwise-lower}, yield
$$
\|D_aF_m*D_bF_m\|_p\ge e^{-m(c+|c|\delta)}
   \left[(1-\delta)^{d\ell_p}\mathcal H_p(A,B)\right]^m \|D_a\mathbf1_I*D_b\mathbf1_J\|_p.
$$
Apply \eqref{eq:weighted-func-upper-bound} to $F_m$, and combine the preceding bound and \eqref{eq:vp-lower-bound} to obtain
$$
e^{-m|c|\delta}\left[(1-\delta)^{d\ell_p}\mathcal H_p(A,B)\right]^m\|D_a\mathbf1_I*D_b\mathbf1_J\|_p\le \gamma^{md+1}\Pi_p(A,B)^m.
$$
Taking $m$-th roots gives
$$
\mathcal H_p(A,B)\le \gamma^{d+1/m} \Pi_p(A,B)\cdot
e^{|c|\delta}(1-\delta)^{-d\ell_p}\|D_a\mathbf1_I*D_b\mathbf1_J\|_p^{-1/m}.
$$
We first let $m\to\infty$ with $\delta$ fixed, then let $\delta\to 0$. This gives \eqref{eq:weighted-geo-upper-bound}.
\end{proof}

\subsection{Comparison of entropy increment rates}
\label{subsec:weighted-shannon-transfer}


For $0<p\le\infty$, we set
$$
\kappa_p=\frac{1-p}{p}, \qquad \lambda_p=p^{1/p}\left(\frac{p+1}{2p}\right)^{1+1/p}.
$$
Here, $\kappa_p=-1$ and $\lambda_p=1/2$ at $p=\infty$. For $0<p\le\infty$, we define
$$
\delta_p=
\begin{cases}
0, & 0<p\le 1,\\
\kappa_p\log \lambda_p, & 1<p\le\infty.
\end{cases}
$$

\begin{prop}\label{prop:weighted-rate-comparison}
For any $a,b>0$ and $1\le p\le\infty$, we have
\begin{equation}\label{eq:weighted-rate-comparison}
\Lambda^{\textup{\text{unif}}}_p(a,b)\le \Lambda_p(a,b)\le \Lambda^{\textup{\text{unif}}}_p(a,b)+\delta_p.
\end{equation}
For any $a>0$ and $0<p\le\infty$, we have
\begin{equation}\label{eq:equal-weight-comparison}
\Lambda_p(a,a)=\Lambda^{\textup{\text{unif}}}_p(a,a)+\delta_p.
\end{equation}
\end{prop}

\begin{proof} 
The first inequality of \eqref{eq:weighted-rate-comparison} immediately follows from the definitions of $\Lambda_p(a,b)$ and $\Lambda^{\text{unif}}_p(a,b)$. We split the second one into two cases: $1<p\le \infty$ and $p=1$.  

\textbf{Inequality \eqref{eq:weighted-rate-comparison}: $1<p\le \infty$}. Fix convex bodies $A, B\subset\R^d$. Let $K=(A+B)/2$. Recall $Q_p(A, B), \Phi_p(s, t)$ and $R_p(f)$ defined in \eqref{eq:weighted-upper-profile}, \eqref{eq:phi} and \eqref{eq:weighted p-KB}, respectively. We have
\begin{equation}\label{eq:q-a-b-lower-bound}
Q_p(A,B)\ge \frac{\Phi_p(1/2, 1/2)}{|A|^{1/p}|B|}=R_p(\mathbf1_K)\,\frac{|K|^{1+1/p}}{|A|^{1/p}|B|}.
\end{equation}
Set $x=|A|^{1/d}$, $y=|B|^{1/d}$. The Brunn--Minkowski inequality gives 
$$
|K|^{1/d}\ge\frac{x+y}{2}.
$$ 
For $1<p<\infty$, set $\ell_p=1+1/p$. Apply the weighted
AM-GM inequality to $px$ and $y$ with weights $1/(p\ell_p)$ and $1/\ell_p$ to obtain
$$
\frac{x+y}{2}=\frac{\ell_p}{2}\left(\frac{px}{p\ell_p}+\frac{y}{\ell_p}\right)
\ge\frac{\ell_p}{2}(px)^{1/(p\ell_p)}y^{1/\ell_p}.
$$
Raising to the power $d\ell_p$ yields 
\begin{equation}\label{eq:volK-lower-bound}
|K|^{1+1/p}\ge \lambda_p^d|A|^{1/p}|B|.
\end{equation}
At $p=\infty$, the preceding bound reads as
\begin{equation}\label{eq:volk-lower-bound-a}
|K|\ge2^{-d}|B|,
\end{equation}
which
follows from $|K|^{1/d}\ge y/2$. For $1<p\le \infty$, we apply \eqref{eq:q-a-b-lower-bound}, \eqref{eq:volK-lower-bound}, \eqref{eq:volk-lower-bound-a} to obtain
$$
Q_p(A,B)\ge \lambda_p^dR_p(\mathbf1_K).
$$
Combined with \eqref{eq:weighted-exact-transfer}, we obtain
\begin{align*}
\Lambda_p(a, b) &=\sup_{d, A, B}\frac{\kappa_p}{d}\log Q_p(A, B)\\
&\le \sup_{d, A, B}\frac{\kappa_p}{d}\left(d\log \lambda_p+\log R_p(\mathrm{1}_K)\right)\\
&\le\delta_p+\sup_{d, K}\frac{\kappa_p}{d}\log R_p(\mathrm{1}_K)\\
&=\Lambda_p^{\text{unif}}(a, b)+\delta_p.
\end{align*}
The last identity follows from the definition of $\Lambda_p^{\text{unif}}(a, b)$ in \eqref{eq:ent-rate-uniform} and identity \eqref{eq:entropy-identity}. 

\textbf{Inequality \eqref{eq:weighted-rate-comparison}: $p=1$}. Let $K\subset\R^d$ be an arbitrary convex body. Let $U_K, V_K$ be independent random vectors distributed uniformly on $K$. For $q>1$, monotonicity of R\'enyi entropy gives $h_q(aU_K+bV_K)\le h_1(aU_K+bV_K)$, whereas $h_q(U_K)=h_1(U_K)=\log|K|$. This gives 
$$
\Lambda_q^{\text{unif}}(a, b)\le \Lambda_1^{\text{unif}}(a, b).
$$
For any i.i.d. log-concave random vectors $X, Y$ in $\R^d$, the $q>1$ case of inequality \eqref{eq:weighted-rate-comparison} and the preceding inequality give
$$
\frac{h_q(aX+bY)-h_p(X)}{d} \le \Lambda_q(a,b)\le \Lambda_q^{\text{unif}}(a,b)+\delta_q\le \Lambda_1^{\text{unif}}(a,b)+\delta_q.
$$
As $q\to 1$, we have $h_q(aX+bY)\to h(aX+bY)$, $h_q(X)\to h(X)$ and $\delta_q\to 0$. Thus letting $q\to1$ gives
$$
\frac{h(aX+bY)-h(X)}{d} \le \Lambda_1^{\text{unif}}(a, b). 
$$
Since this holds for any i.i.d. log-concave random vectors $X, Y$ in $\R^d$, taking the supremum over $d, X$ gives
$$
\Lambda_1(a, b)\le \Lambda_1^{\text{unif}}(a, b).
$$
The reverse inequality is trivial. Thus we have 
$$
\Lambda_1(a, b)= \Lambda_1^{\text{unif}}(a, b).
$$ 
This proves the $p=1$ case of \eqref{eq:weighted-rate-comparison}, as well as \eqref{eq:weighted-shannon-transfer}.

\textbf{Equal-weight identity \eqref{eq:equal-weight-comparison}.}
Fix $a>0$ and set $b=a$. For convex bodies $A,B\subset\R^d$,
write $K=(A+B)/2$. Since the two dilation factors are equal, we have $\phi_{s,t}=\phi_{t,s}$, and hence
$\Phi_p(s,t)=\Phi_p(t,s)$. For $0<p\le\infty$, Lemma~\ref{lem:logconcave-psi} gives
$$
\Phi_p(1/2,1/2)\ge \sqrt{\Phi_p(t,1-t)\cdot\Phi_p(1-t,t)}=\Phi_p(t,1-t).
$$
Note $\|\mathbf1_K\|_1\|\mathbf1_K\|_p=|K|^{1+1/p}$. Thus we obtain
\begin{equation}\label{eq:mid-max}
\sup_{0\le t\le1}\Phi_p(t,1-t)=\Phi_p(1/2,1/2)=|K|^{1+1/p}R_p(\mathbf1_K), \qquad 0<p\le\infty.
\end{equation}

\textbf{Orders $1<p\le\infty$.} Fix a convex body $L\subset\R^d$ and take $A=rL$, $B=L$, where $r>0$. Convexity gives $K=((1+r)/2)L$. For any $c>0$, one can verify that  $R_p(\mathbf1_{cL})=R_p(\mathbf1_L)$. Using \eqref{eq:weighted-upper-profile} and \eqref{eq:mid-max}, we have
\begin{align*}
Q_p(rL,L) &=\frac{|K|^{1+1/p}}{|rL|^{1/p}|L|}\,R_p(\mathbf1_K)=\left[\left(\frac{1+r}{2}\right)^{1+1/p}r^{-1/p}\right]^d R_p(\mathbf1_L).
\end{align*}
For $1<p<\infty$, we select $r=1/p$, and the bracket equals
$\lambda_p$. For $p=\infty$, the bracket
is $(1+r)/2$, which tends to $\lambda_\infty=1/2$ as $r\to0$.
Every $r>0$ gives a pair of convex bodies admissible in
\eqref{eq:weighted-exact-transfer}. Testing that pair at $r=1/p$ for
finite $p$, or passing to the limit $r\to 0$ in the resulting
bound for $p=\infty$, gives in both cases
$$
\Lambda_p(a,a)\ge \frac{\kappa_p}{d}\log R_p(\mathbf1_L)+\kappa_p\log\lambda_p=\frac{h_p(aU_L+aV_L)-\log|L|}{d}+\delta_p.
$$
Here, $U_L$ and $V_L$ are independent random vectors uniformly distributed on $L$. Taking the supremum over $d,L$ gives 
$$
\Lambda_p(a,a)\ge \Lambda^{\text{unif}}_p(a,a)+\delta_p.
$$
The reverse inequlity follows from \eqref{eq:weighted-rate-comparison}. Thus we have the identity
$$
\Lambda_p(a,a)= \Lambda^{\text{unif}}_p(a,a)+\delta_p.
$$

\textbf{Orders $0<p<1$.}
Let $A, B\subset\R^d$ be arbitrary convex bodies. By\eqref{eq:weighted-upper-profile} and \eqref{eq:mid-max}, 
$$
Q_p(A,B)=\frac{\Phi_p(0,1)}{\sup_{0\le t\le1}|K_t|\,|K_{1-t}|^{1/p}}\le\frac{\Phi_p(1/2,1/2)}{|K|^{1+1/p}}=R_p(\mathbf1_K).
$$
Combined with \eqref{eq:weighted-exact-transfer}, we obtain
\begin{align*}
\Lambda_p(a, a) &\le \sup_{d, A, B}\frac{\kappa_p}{d}\log R_p(\mathrm{1}_K)\le\sup_{d, K}\frac{\kappa_p}{d}\log R_p(\mathrm{1}_K)=\Lambda_p^{\text{unif}}(a, a).
\end{align*}
The last identity follows from the definition of $\Lambda_p^{\text{unif}}(a, a)$ in \eqref{eq:ent-rate-uniform} and identity \eqref{eq:entropy-identity}. The reverse inequality is trivial. Thus we have the identity $\Lambda^{\text{unif}}_p(a,a)=\Lambda_p(a,a)$.
\end{proof}

\section{Min-entropy, geometric symmetry, and covering}
\label{sec:weighted-min-entropy}


Let $X$ and $Y$ be independent copies of a log-concave random vector in $\R^d$. An elementary bound on the min-entropy increment $h_\infty(X+Y)-h_\infty(X)$ is $d\log 4$. It is a folklore conjecture that exponential random vectors give the optimal bound 
\begin{equation}\label{eq:min-entropy-sharp}
h_\infty(X+Y)-h_\infty(X)\le d. 
\end{equation}
The scalar case has been verified by Fu and Li \cite{FL25}. As far as we know, there is no dimension-linear improvement of the elementary bound $d\log 4$ yet. In this section, we establish the first such an improvement via relating the (weighted) min-entropy increment for log-concave random vectors to the (weighted) K\"ovner--Besicovitch measure of symmetry for convex bodies.

\subsection{Weighted K\"ovner–Besicovitch equivalence}

Let $K\subset\R^d$ be a convex body. According to Gr\"unbaum \cite{Gru63}, the \textit{K\"ovner--Besicovitch measure of symmetry} $\Delta_{\text{KB}}(K)$ is defined by 
\begin{equation}\label{eq:KB}
\Delta_{\text{KB}}(K):=\sup_{z\in\R^d}\frac{|K\cap(z-K)|}{|K|}.
\end{equation}
One can check that $\Delta_{\text{KB}}(K)$ is affine invariant; that is, $\Delta_{\text{KB}}(T(K))=\Delta_{\text{KB}}(K)$ for all invertible affine maps $T: \mathbb{R}^d\to \mathbb{R}^d$. The elementary bound $\Delta_{\text{KB}}(K)\ge 2^{-d}$ appears in several works, e.g., Chakerian and Stein \cite{CS65}, and V. Milman and Pajor \cite{MP00}. It is a folklore conjecture that a $d$-dimensional simplex  yields the optimal lower bound
\begin{equation}\label{eq:KB-sharp}
\Delta_{\text{KB}}(K)\ge (2/e)^{d}. 
\end{equation}
Estimates of $\Delta_{\text{KB}}(K)$ play a central role on the study of Hadwiger's covering problem \cite{HSTV22, CHMT24}. In terms of the isotropic constant $L_K$,
Campos, van Hintum, Morris, and Tiba \cite{CHMT24} proved that
\begin{equation}\label{eq:KB-record}
\Delta_{\text{KB}}(K)\ge \exp\left(\frac{d}{2^{15}L_K^2}\right)2^{-d}.
\end{equation}
This, combined with the resolution of Bourgain's slicing problem \cite{Bie26, KL25}, gives the first exponential improvement of the elementary bound $2^{-d}$. The recent report from OpenAI \cite{AI26} shows $L_K\le1/e$, which resolves the strong slicing problem. Together with \eqref{eq:KB-record}, this gives the lower bound $c^{d}$ with $c=\exp(e^2/2^{15})/2\approx 0.50011$. Corollary~\ref{coro:min-entropy-KB-bound} below gives the unconditional improvement to $(16/27)^d$.

Now we introduce a weighted analogue of $\kb(K)$. For any $a, b>0$, we define the \textit{weighted K\"ovner--Besicovitch measure of symmetry} $\Delta_{a,b}(K)$ by
\begin{equation}\label{eq:weighted-KB}
\Delta_{a,b}(K):=\left(\frac{a+b}{ab}\right)^d
\sup_{0\le u\le1}\ \sup_{z\in\R^d}\frac{|auK\cap(z-b(1-u)K)|}{|K|}.
\end{equation}

\begin{lem}\label{lem:equal-weight-KB}
For every $a>0$ and convex body $K\subset\mathbb{R}^d$, we have
\begin{equation}\label{eq:equal-weight-KB}
\Delta_{a,a}(K)=\kb(K).
\end{equation}
\end{lem}

\begin{proof}
Fix $z\in\R^d$. For $0\le u\le1$, we write
$$
E_u=auK\cap(z-a(1-u)K).
$$
Clearly, $E_u\subseteq auK$ and $z-E_u\subseteq a(1-u)K$. Combined with the convexity of $K$, we have
$$
E^*:=\frac{E_u+(z-E_u)}{2}\subseteq \frac{auK+a(1-u)K}{2}=\frac{aK}{2}.
$$
Observing $E^*=z-E^*$, it follows that
$$
E^*\subseteq \frac{a K}{2}\cap \left(z-\frac{a K}{2}\right)=E_{1/2}.
$$
Apply the Brunn--Minkowski inequality to obtain
$$
|E_{1/2}|^{1/d}
\ge\left|\frac{E_u+(z-E_u))}2\right|^{1/d}
\ge \frac{|E_u|^{1/d}+|z-E_{u}|^{1/d}}2=|E_u|^{1/d}.
$$
Thus the midpoint $u=1/2$ maximizes the overlap for every $z$. Substituting $u=1/2$ in
\eqref{eq:weighted-KB} and writing $z=(a/2)w$ gives
$$
\Delta_{a,a}(K)
=\left(\frac2a\right)^d\sup_{z\in\R^d}\frac{|(a/2)K\cap(z-(a/2)K)|}{|K|}
=\sup_{w\in\R^d}\frac{|K\cap(w-K)|}{|K|}=\kb(K).
$$
\end{proof}

The following result establishes an exact correspondence between the geometric rate of the weighted K\"ovner--Besicovitch measure of symmetry for convex bodies and the entropic rate of the weighted min-entropy increment for log-concave random vectors.

\begin{thm}\label{thm:weighted-KB-equivalence}
Fix $c>0$. The following two assertions are equivalent.
\begin{enumerate}
\item For every integer $d\ge1$ and every convex body $K\subset\R^d$,
$$
\Delta_{a,b}(K)\ge c^d.
$$
\item For every integer $d\ge1$ and any i.i.d. log-concave random vectors $X, Y$ in $\R^d$, 
$$
h_\infty(aX+bY)-h_\infty(X)\le d\log\frac{a+b}{c}.
$$
\end{enumerate}
Particularly, for $a=b=1$, the conjectured optimal bound for the K\"ovner--Besicovitch measure of symmetry \eqref{eq:KB-sharp} is equivalent to the corresponding conjectured optimal bound for the min-entropy increment \eqref{eq:min-entropy-sharp}.
\end{thm}

\begin{proof}
We first prove the asserted equivalence assuming the following identity \begin{equation}\label{eq:Q-KB-identity}
\inf_{A}Q_\infty(A,B)=\frac{\Delta_{a,b}(B)}{(a+b)^d},
\end{equation}
where $Q_\infty(A,B)$ is defined in \eqref{eq:weighted-upper-profile} and the infimum is taken over convex bodies $A\subset\R^d$. By identity \eqref{eq:weighted-exact-transfer} with $\kappa_\infty=-1$ and identity \eqref{eq:Q-KB-identity}, we obtain
\begin{align*}
 \Lambda_\infty(a,b)
 &=\sup_{d, A, B}\left(-\frac1d\log Q_\infty(A,B)\right)=\log(a+b)+\sup_{d, B}\left(-\frac1d\log\Delta_{a,b}(B)\right),
\end{align*}
where the suprema are taken over integers $d\ge 1$ and convex bodies $A, B\subset\R^d$. Together with $\Lambda_\infty(a,b)$ defined in \eqref{eq:ent-rate}, the preceding identity reads as
$$
\sup_{d, X}\frac{h_\infty(aX+bY)-h_\infty(X)}{d}
=\log(a+b)+\sup_{d, B}\left(-\frac1d\log\Delta_{a,b}(B)\right).
$$
This gives the asserted equivalence.

We next prove the hypothesis \eqref{eq:Q-KB-identity}. For bounded measurable sets $E,F\subset\R^d$, we write
$$
\mathcal O(E,F)=\sup_{z\in\R^d}|E\cap(z-F)|.
$$
The convolution in \eqref{eq:phi} is
$$
\phi_{s,t}(z)=\frac{1}{(ab)^d}\int_{\R^d}\mathbf1_{aK_s}(y)\mathbf1_{bK_t}(z-y)\,dy
 =\frac{|aK_s\cap(z-bK_t)|}{(ab)^d}.
$$
Thus $Q_\infty(A,B)$ defined in \eqref{eq:weighted-upper-profile} reads as
\begin{equation}\label{eq:Q-O-identity}
Q_\infty(A,B)=\sup_{0\le u\le 1}\frac{\|\phi_{u, 1-u}\|_\infty}{|B|}=\sup_{0\le u\le1}\frac{\mathcal O(aK_u,bK_{1-u})}{(ab)^d|B|}.
\end{equation}
To give a lower bound of $Q_\infty(A,B)$, we choose any $x\in A$ and, by definition, have 
$$
K_u\supset (1-u)x+uB,\qquad K_{1-u}\supset ux+(1-u)B.
$$
By inclusion and translation invariance, it follows for each $u$ that
$$
\mathcal O(aK_u,bK_{1-u})\ge\mathcal O(auB,b(1-u)B).
$$
Combined with \eqref{eq:Q-O-identity} and \eqref{eq:weighted-KB}, we obtain for every $A$ that 
\begin{equation}\label{eq:Q-lower}
Q_\infty(A,B)\ge \frac{\Delta_{a,b}(B)}{(a+b)^{d}}.
\end{equation}
For the reverse bound, we take $A=\eta B$ with $0<\eta<1$. The convexity
of $B$ gives $K_u=r_u B$, where $r_u=\eta+(1-\eta)u$.
Since $r_u+r_{1-u}=1+\eta$,
we put $v=r_u/(1+\eta)$, so that $1-v=r_{1-u}/(1+\eta)$. Then we have
\[
 \mathcal O(aK_u,bK_{1-u})
  =(1+\eta)^d\mathcal O(avB,b(1-v)B).
\]
Since $0\le v\le 1$, the above identity, \eqref{eq:weighted-KB} and the lower bound \eqref{eq:Q-lower} give
$$
\frac{\Delta_{a,b}(B)}{(a+b)^d}
\le \inf_A Q_\infty(A,B)
\le Q_\infty(\eta B,B)
\le (1+\eta)^d\,\frac{\Delta_{a,b}(B)}{(a+b)^d}.
$$
Letting $\eta\to0$ proves the claim \eqref{eq:Q-KB-identity}. 
\end{proof}


\subsection{The second moment of overlap}\label{sec:2nd-moment}

For $0\le r\le1$ and $z\in\R^d$, the normalized sum overlap function $F_r(z)$ is defined by
\begin{equation}\label{eq:F_r-z}
F_r(z):=\frac{|K\cap(z-rK)|}{|K|}.
\end{equation}
The goal here is to establish an upper bound on the second moment of $F_r(z)$, which will be used to give a lower bound on the weighted K\"ovner--Besicovitch measure of symmetry $\Delta_{a, b}(K)$ and, consequently, an upper bound on the weighted min-entropy increment.

\begin{lem}\label{lem:BK-level-moments}
Let $K\subset\mathbb R^d$ be a convex body, and let $u:K\to[0,1]$ be a concave function such that $u(x_{0})=1$ for some $x_{0}\in K$. For every $j\ge0$, we have
\begin{equation}\label{eq:BK-level-moments}
 \frac{\int_{\R^d} u(z)^{d+j}dz}{\int_{\R^d} u(z)^ddz}
 \ge \frac{B(d+j+1,d)}{B(d+1,d)}=\frac{\binom{2d}{d}}{\binom{2d+j}{d}}.
\end{equation}
For $j>0$, equality holds if and only if $|\{u\geq t\}|/(1-t)^d$ is constant on $(0,1)$. Here, $B(\cdot, \cdot)$ is the Beta function. 
\end{lem}

\begin{proof}
Without loss of generality, we assume that $x_0=0$ and $u(0)=1$. For $0<t<1$, we write 
$$w(t)=\frac{|\{u>t\}|}{(1-t)^d}.$$
We first show that $w$ is nondecreasing. For $0<s<t<1$ and $x \in \{u>s\}$, the concavity of $u$ and $u(0)=1$ gives
$$
u\left(\frac{1-t}{1-s}x\right)\ge \left(1-\frac{1-t}{1-s}\right)u(0)+\frac{1-t}{1-s}u(x)\ge t,
$$
which gives the inclusion
$$
\frac{\{u\ge s\}}{1-s}\subseteq \frac{\{u\ge t\}}{1-t}.
$$ 
Hence, $w(t)$ is nondecreasing. 

Set $d\nu(t)=t^{d-1}(1-t)^d\,dt$ for $t\in (0,1)$. By the layer-cake formula, we have
\begin{align*}
\int_{\R^d} u(z)^ddz &=d\int_0^1 t^{d-1}|\{u\ge t\}|dt=d\int_0^1w(t)d\nu(t),\\
\int_{\R^d} u(z)^{d+j}dz &=(d+j)\int_0^1 t^{d+j-1}|\{u\ge t\}|dt=(d+j)\int_0^1t^{j}w(t)d\nu(t).
\end{align*}
Since $t^j$ and $w(t)$ are both nondecreasing, 
\begin{equation}\label{eq:Chebyshev-integral}
\int_0^1\int_0^1 (t^j-s^j)(w(t)-w(s))\,d\nu(t)d\nu(s)\ge0.
\end{equation}
Expand the integrand  to obtain
\begin{align*}
\frac{\int_{\R^d} u(z)^{d+j}dz}{\int_{\R^d} u(z)^ddz}\ge \frac{d+j}{d}\cdot \frac{\int_0^1 t^j\,d\nu(t)}{\int_0^1 d\nu(t)}=\frac{d+j}{d}\cdot\frac{B(d+j, d+1)}{B(d, d+1)}=\frac{\binom{2d}{d}}{\binom{2d+j}{d}}.
\end{align*}

For $j>0$, equality holds if and only if the equality in \eqref{eq:Chebyshev-integral} holds, which occurs precisely when $w$ is constant almost everywhere on $(0,1)$. Since $w$ is nondecreasing, it follows that $w$ is constant on $(0,1)$.
\end{proof}

\begin{lem}\label{lem:second-moment}
For every convex body $K\subset\mathbb R^d$ and $0<r\leq1$, we have 
\begin{equation}\label{eq:BK-weighted-two-moment}
\frac{1}{|K|}\int_{\mathbb R^d} F_r(z)^2 dz \geq r^{2d}J_{d}(r).
\end{equation}
Every simplex attains equality. Here,  
$$
J_d(r)=\frac{1}{B(d+1,d)}\int_0^1 t^d(1-t)^{d-1}(1-r+rt)^d\,dt.
$$
\end{lem}

\begin{proof}
We define the normalized difference overlap function
$$
G(z)=\frac{|K\cap(z+K)|}{|K|}.
$$
Write $g(x)=\mathbf 1_{K}(x)$, $g_{r}(x)=\mathbf 1_{rK}(x)$ and $g_{-}(x)=g(-x)$. Then we have 
\begin{align*}
g\ast g_{-}(z)&=g\ast g_{-}(-z)=|K\cap(z+K)|, \\
g\ast g_{r}(z) &=|K\cap(z-rK)|,\\
g_{r}\ast g_{r,-}(z)&=g_{r}\ast g_{r,-}(-z)=|rK\cap(z+rK)|.
\end{align*}
Tonelli's theorem gives
\begin{equation}\label{eq:F-1-moment}
\int_{\mathbb R^d}G(z)dz=|K|.
\end{equation}
Note that $(g\ast g_{r})_{-}=g_{-}\ast g_{r,-}$. By the associativity and commutativity of convolution, we obtain
\begin{align}
\int_{\mathbb R^d}F_r(z)^2dz
&=\frac{1}{|K|^2}\int_{\mathbb R^d}(g\ast g_{r})^2(z)dz\notag\\
&=\frac{((g\ast g_{r})\ast(g\ast g_{r})_{-})(0)}{|K|^2}\notag\\
&=\frac{((g\ast g_{-})\ast(g_{r}\ast g_{r,-}))(0)}{|K|^2}\notag\\
&=r^d\int_{\mathbb R^d}G(z)G(z/r)dz \notag\\ 
&=r^{2d}\int_{\mathbb R^d}G(z)G(rz)dz \label{eq:F-2-moment}.
\end{align}

We next show that $u(z)=G(z)^{1/d}$ is concave. Set $A_z=K\cap(z+K)$ for $z\in K-K$. If $z,z'\in K-K$ and $0\le\theta\le1$, one can check that
$$
(1-\theta)A_z+\theta A_{z'} \subseteq A_{(1-\theta)z+\theta z'}.
$$
Combining the Brunn--Minkowski inequality, we have
\begin{align*}
G((1-\theta)z+\theta z')^{1/d} &\ge \frac{|(1-\theta)A_z+\theta A_{z'}|^{1/d}}{|K|^{1/d}}\\
&\ge \frac{(1-\theta)|A_z|^{1/d}+\theta |A_{z'}|^{1/d}}{|K|^{1/d}}\\
&=(1-\theta)G(z)^{1/d}+\theta G(z')^{1/d}.
\end{align*}
This proves the concavity of $u$. 

Note that $u(0)=1$. Then, for $z\in K-K$, we obtain,
\begin{equation}\label{eq:concavity estimate}
G(rz)=u(rz)^{d}\ge(1-r+ru(z))^d.
\end{equation}
Apply Lemma~\ref{lem:BK-level-moments} to each term of the binomial
expansion and use \eqref{eq:F-1-moment} to obtain
\begin{align} \label{eq:F-2-moment-lower}
\int_{\R^d}G(z)G(rz)\,dz
&\ge\sum_{j=0}^d\binom dj(1-r)^{d-j}r^j\int_{K-K}u(z)^{d+j}dz \notag\\
&\ge\sum_{j=0}^d\binom dj(1-r)^{d-j}r^j\cdot\frac{B(d+j+1,d)}{B(d+1,d)}\int_{K-K}G(z)dz.
\end{align}
One can check the integral representation
$$
\sum_{j=0}^dB(d+j+1,d)\binom dj(1-r)^{d-j}r^j=\int_0^1 t^d(1-t)^{d-1}(1-r+rt)^d\,dt.
$$
This, together with \eqref{eq:F-2-moment} and \eqref{eq:F-2-moment-lower}, gives \eqref{eq:BK-weighted-two-moment}.

To verify sharpness, let $K$ be a simplex with vertices $v_0,\ldots,v_d$. For $z\in\mathbb R^d$, write $
z=\sum_{i=0}^d b_iv_i$ with $\sum_{i=0}^d b_i=0$. Define $B(z)=\sum_{i=0}^d\max\{b_i,0\}$. By the barycentric representation of a simplex, one can check $K-K=\{z:B(z)\leq1\}$, and for $z\in K-K$,
$$
K\cap(z+K)=\sum_{i=0}^d\max\{b_i,0\}v_i+(1-B(z))K.
$$
Consequently, $G(z)=(1-B(z))^d$, and hence $u(z)=1-B(z)$. Since $B$ is positively homogeneous, we have
$$
u(rz)=(1-r)u(0)+ru(z),
$$
so equality holds in \eqref{eq:concavity estimate}. Moreover, 
$$
\{z\in K-K:u(z)\geq t\}=\{z:B(z)\leq1-t\}=(1-t)(K-K).
$$
Thus, $|\{u\geq t\}|/(1-t)^d=|K-K|$ is constant on $(0,1)$. By the equality condition in Lemma \ref{lem:BK-level-moments}, equality also holds in \eqref{eq:F-2-moment-lower}. Therefore, equality holds throughout the proof, yielding the inequality \eqref{eq:BK-weighted-two-moment} is sharp, with equality attained by every simplex.    
\end{proof}

\subsection{Min-entropy increment and Hadwiger's covering problem}

\begin{lem}\label{lem:weighted-KB-rep}
Let $a\ge b>0$. For any convex body $K\subset\R^d$, we have
\begin{equation}\label{eq:weighted-KB-rep}
\Delta_{a,b}(K)=\sup_{0\le r\le1}\sup_{z\in\R^d}\left(\frac{a+b}{b+ar}\right)^d F_r(z).
\end{equation}
Here, $F_r(z)$ is the normalized sum overlap function defined in \eqref{eq:F_r-z}.
\end{lem}

\begin{proof}
As defined in \eqref{eq:weighted-KB}, we have
\begin{equation}\label{eq:weighted-KB-1}
\Delta_{a,b}(K)=\left(\frac{a+b}{ab}\right)^d\sup_{0\le u\le1}\sup_{ z\in\R^d}\frac{|auK\cap(z-b(1-u)K)|}{|K|}.
\end{equation}
Set $u_0=b/(a+b)$. We take the outer supremum over sub-intervals $[0, u_0]$ and $[u_0, 1]$, separately. For $u\in [0, u_0]$, make the change of variable
$$
r=\frac{au}{b(1-u)}, \qquad u=\frac{br}{a+br}. 
$$
Then $[0, u_0]$ is mapped to $[0, 1]$. We have
\begin{align}\label{eq:u_0-}
&\quad\sup_{0\le u\le u_0}\sup_{ z\in\R^d}\,\frac{|auK\cap(z-b(1-u)K)|}{|K|}\notag\\
&=\sup_{0\le u\le u_0}\sup_{ z\in\R^d}\,\frac{|b(1-u)K\cap (z-auK)|}{|K|}\notag\\
&=\sup_{0\le u\le u_0}\sup_{ z\in\R^d}\,\frac{(b(1-u))^d}{|K|}\left|K\cap \left(\frac{z}{b(1-u)}-\frac{au K}{b(1-u)}\right)\right|\notag\\
&=\sup_{0\le r\le 1}\sup_{ z\in\R^d}\,\frac{1}{|K|}\left(\frac{ab}{a+br}\right)^d\left|K\cap \left(\frac{a+br}{ab}z-rK\right)\right|\notag\\
&=\sup_{0\le r\le 1}\sup_{ w\in\R^d}\,\left(\frac{ab}{a+br}\right)^d\frac{|K\cap (w-rK)|}{|K|}.
\end{align}
For $u\in [u_0, 1]$, make the change of variable
$$
r=\frac{b(1-u)}{au}, \qquad u=\frac{b}{b+ar}. 
$$
Then $[u_0, 1]$ is mapped to $[0, 1]$. Analogously, we obtain
\begin{equation}\label{eq:u_0+}
\sup_{u_0\le u\le 1}\sup_{ z\in\R^d}\,\frac{|auK\cap(z-b(1-u)K)|}{|K|}=\sup_{0\le r\le 1}\sup_{ w\in\R^d}\,\left(\frac{ab}{b+ar}\right)^d\frac{|K\cap (w-rK)|}{|K|}.
\end{equation}
Since $a\ge b$, we have $b+ar\le a+br$. Combine \eqref{eq:weighted-KB-1}, \eqref{eq:u_0-}, \eqref{eq:u_0+} and \eqref{eq:F_r-z} to obtain \eqref{eq:weighted-KB-rep}.
\end{proof}

\begin{thm}\label{thm:BK-weighted-optimized}
Let $a\ge b>0$. We define 
\begin{equation*}\label{eq:BK-weighted-energy-coefficient}
c_{a,b}=\max_{0\le r\le1}\left(\frac{a+b}{b+ar}\right)\,\beta(r), \qquad \beta(r)=4\max_{0\le s\le1}rs(1-s)(1-rs).
\end{equation*}
For every convex body $K\subset\mathbb R^d$, we have
\begin{equation}\label{eq:weighted-KB-lower}
\Delta_{a,b}(K)\geq c_{a,b}^d.
\end{equation}
Consequently, for any i.i.d log-concave random vectors $X,Y $ in $\R^d$, we have
\begin{equation}\label{eq:weighted-min-entropy-increment-bound}
h_\infty(aX+bY)-h_\infty(X)\le d\log\frac{a+b}{c_{a, b}}.
\end{equation}
\end{thm}

We first justify the auxiliary estimate 
\begin{equation}\label{eq:J-beta}
r^dJ_d(r)\ge\beta(r)^d, \qquad 0\le r\le 1.
\end{equation}
The case $r=0$ is trivial. Fix $0<r\le1$ and a $d$-dimensional simplex $\Delta_d$.  We write
$$
\psi_r(K)=\frac{1}{|K|}\int F_r(z)^2\,dz.
$$
Every simplex attains the equality of Lemma~\ref{lem:second-moment}. Therefore, we have $\psi_r(\Delta_d)=r^{2d}J_d(r)$. Let $\Delta_d^{\times m}$ denote the Cartesian product of $m$ copies of $\Delta_d$. Note $\psi_r(\Delta_d^{\times m})=\psi_r(\Delta_d)^m$.  We apply Lemma~\ref{lem:second-moment} 
to $\Delta_d^{\times m}$ in dimension $md$ to obtain
$$
r^{2md}J_d(r)^m=\psi_r(\Delta_d^{\times m})\ge r^{2md}J_{md}(r),
$$
and hence,
\begin{equation}\label{eq:prod}
J_d(r)^{1/d}\ge J_{md}(r)^{1/(md)}.
\end{equation}
To evaluate the limit, we set $q_r(s)=s(1-s)(1-rs)$ and
$w_r(s)=(1-s)(1-rs)$.  The substitution $s=1-t$ gives
$$
J_n(r)=\frac{A_n(r)}{A_n(0)},
$$
where
$$
A_n(r)=\int_0^1q_r(s)^{n-1}w_r(s)\,ds,\qquad A_n(0)=B(n+1,n).
$$
One can check that
$A_n(r)^{1/n}\to\max_{0\le s\le1}q_r(s)$ as $n\to\infty$.
Since $\max_{0\le s\le1} q_0(s)=1/4$, it follows that
$J_n(r)^{1/n}\to4\max_{0\le s\le1} q_r(s)$.  Letting $m\to\infty$ in 
inequality \eqref{eq:prod} and multiplying by $r$ proves
\begin{equation*}\label{eq:beta-lower-bound}
 r^dJ_d(r)\ge\left(4r\max_{0\le s\le1}q_r(s)\right)^d
 =\beta(r)^d.
\end{equation*}

\begin{proof} [Proof of Theorem \ref{thm:BK-weighted-optimized}]
Recall $F_r(z)$ defined in \eqref{eq:F_r-z}. One can check that
$$
\int_{\R^d}F_r(w)dw=r^d|K|.
$$
Integrate the following inequality
$$
\sup_{z\in\R^d}F_r(z)\cdot F_r(w)\ge F_r(w)^2
$$
and apply Lemma \ref{lem:second-moment} and inequality \eqref{eq:J-beta} to obtain
\begin{equation}\label{eq:sup-F_r-bound}
\sup_{z\in\R^d}F_r(z)\ge\frac{1}{r^d|K|}\int_{\R^d}F_r(w)^2dw\ge r^{d}J_d(r)\ge \beta(r)^d.
\end{equation}
Combined with Lemma \ref{lem:weighted-KB-rep}, this gives
$$
\Delta_{a,b}(K)\geq \sup_{0<r\le1}\left(\frac{a+b}{b+ar}\right)^d \beta(r)^d= c_{a,b}^d.
$$
Then, by Theorem \ref{thm:weighted-KB-equivalence}, we have 
$$
h_\infty(aX+bY)-h_\infty(X)\le d\log\frac{a+b}{c_{a,b}}.
$$
\end{proof}

\begin{coro}\label{coro:min-entropy-KB-bound}
For every convex body $K\subset\R^d$, we have
\begin{equation}\label{eq:KB-lower-bound}
\kb(K)\ge \frac{{2d\choose d}}{{3d\choose d}}\ge (16/27)^d.
\end{equation}
For any i.i.d. log-concave random vectors $X, Y$ in $\R^d$, we have
\begin{equation}\label{eq:min-entropy-upper-bound}
h_\infty(X+Y)-h_\infty(X)\le d\log(27/8).
\end{equation}
\end{coro}

\begin{proof}
Combining definitions \eqref{eq:KB} and \eqref{eq:F_r-z}, we have $\kb(K)=\sup_{z\in \mathbb {R}^n}F_{1}(z)$. Then, applying \eqref{eq:sup-F_r-bound} with $r=1$, we obtain 
$$
\kb(K)\ge J_d(1)=\frac{B(2d+1, d)}{B(d+1, d)}=\frac{{2d\choose d}}{{3d\choose d}}.
$$
The binomial ratio is $\prod_{j=1}^d(d+j)/(2d+j)$. Since the function $\log((1+x)/(2+x))$ is increasing on $(0, \infty)$, we have
$$
\frac1d\log\frac{\binom{2d}{d}}{\binom{3d}{d}}\ge \int_0^1\log\left(\frac{1+x}{2+x}\right)dx=\log\left(\frac{16}{27}\right),
$$
which yields \eqref{eq:KB-lower-bound}. Combining this with \eqref{eq:equal-weight-KB} and applying Theorem \ref{thm:weighted-KB-equivalence} with $a=b$, we obtain \eqref{eq:min-entropy-upper-bound}.
\end{proof}

Hadwiger’s covering problem asks: How many translates of the interior of a convex body
$K\subset\R^d$ are needed to cover $K$? That is, it asks for the value 
$$
N(K)=\min \left\{n\in\mathbb{N}:~\exists~x_1, \cdots, x_n\in\mathbb{R}^d~\text{such that}~K\subset \cup_{i=1}^n (x_i+\text{int}(K))\right\}.
$$
Hadwiger conjectured that $N(K)\le 2^d$ for all convex bodies $K\subset\R^d$. The planar case was proved by Levi \cite{Lev55}. Very recently,  the resolution of the conjecture in three dimensions was claimed in \cite{APZ26}. The following bound for general dimensions follows from the Roger-Shephard inequality \cite{RS57}, together with a bound of Rogers \cite{Rog57},
$$
N(K)=O\big(4^d\sqrt d\log d\big).
$$
The first major advance was made by Huang, Slomka, Tkocz and Vritsiou \cite{HSTV22}, which gives a quasi-exponential improvement
$$
N(K)\le e^{-\Omega(\sqrt d)}\cdot 4^d.
$$
Combined with $L_K\le1/e$ reported by OpenAI \cite{AI26}, Theorem 1.2 of Campos, van Hintum, Morris, and Tiba \cite{CHMT24} gives the first exponential improvement
$$
N(K)\le O(d\log d)\cdot c^d, \qquad c=4\exp(-e^2/2^{15})\approx 3.99909.
$$
Both works \cite{HSTV22, CHMT24} deduce upper bounds on $N(K)$ from lower bounds on $\kb(K)$. Following the same approach, we have the following improvement. 

\begin{coro}\label{coro:Hadwiger-bound}
For a convex body $K\subset \mathbb{R}^d$, we have
$$
N(K)\le O(d\log d)\left(\frac{27}{8}\right)^d.
$$
\end{coro}

\begin{proof}
It has been shown in \cite{CHMT24} that
$$
N(K)\le O(d\log d)\cdot 2^d\cdot (\kb(K))^{-1}.
$$
Then the statement follows from \eqref{eq:KB-lower-bound}.
\end{proof}


\section{Shannon entropy increments and Gaussian tilts}\label{sec:Shannon order}

Let $X$ and $Y$ be i.i.d. log-concave random vectors in $\R^d$. An elementary bound on the Shannon entropy increment $h(X+Y)-h(X)$ is $d\log 2$. In this section, we establish an improved bound $d(\log 2-\varepsilon)$ for some absolute constant $\varepsilon>0$. As far as we know, this is the first dimension-linear improvement of the elementary bound. Our method is based on Gaussian tilts of log-concave measures introduced by Brazitikos \cite{Bra26}, which may be thought of as a deterministic version of Eldan’s stochastic localization.

\subsection{Gaussian tilts and related quantities}

Let $\mu$ be an isotropic log-concave probability measure on $\R^d$. For $t\ge0$, we define the Gaussian-tilted measure $\mu_t$ and corresponding partition function $Z(t)$ by
\begin{equation}\label{eq:Gaussian tilt}
d\mu_t(x)=\frac{1}{Z(t)}e^{-\frac{t|x|^2}{2}}\,d\mu(x), \qquad Z(t)=\int_{\R^d} e^{-\frac{t|x|^2}{2}}\,d\mu(x).
\end{equation}
Let $X_t$ be a random vector distributed according to $\mu_t$. The following notations and identities are needed in the present and subsequent sections. We set
\begin{equation}\label{eq:w_t}
b_t=\E X_t,\qquad A_t=\Cov(X_t),\qquad W_t(x)=|A_t^{-1/2}(x-b_t)|^2,
\end{equation}
\begin{equation}\label{eq:H-P}
H(t)=1-\frac{\E|X_t|^2}{d}, \qquad P(t)=-\frac{\log\det A_t}{d}.
\end{equation}
Differentiation along the Gaussian tilt gives
\begin{align}
H'(t) &=\frac{1}{2d}\,\Var(|X_t|^2), \label{eq:h_t-deriv}\\
A_t' &=-\frac{1}{2}\,\Cov((X_t-b_t)\otimes (X_t-b_t), |X_t|^2), \label{eq:a_t-deriv}\\
P'(t) &=-\frac{1}{d}\,\tr(A_t^{-1}A_t')=\frac{1}{2d}\,\Cov(W_t(X_t), |X_t|^2), \label{eq:p_t-deriv}\\
(\log Z)'(t) &=-\frac{1}{2}\,\E |X_t|^2=\frac{d}{2}(H(t)-1). \label{eq:log-z-deriv}
\end{align}
Identity \eqref{eq:p_t-deriv} is obtained using Jacobi's formula for the derivative of determinant. Other identities follow from direct calculations.

The following result combines Theorem 1.1 and part of Corollary 1.3 from Chen and Klartag \cite{CK26}, which yields the optimal value of the universal constant in the thin-shell theorem of Klartag and Lehec \cite{KL25} for log-concave distributions in high dimensions.

\begin{lem}[Chen-Klartag, \cite{CK26}]\label{lem:CK-variance}
For any isotropic log-concave random vector $X$ in $\R^d$, 
\begin{equation} \label{eq:CK-variance}
\operatorname{Var}(|X|^2)\le 8d.
\end{equation}
Equality is attained when the coordinates of $X$ are independent standard, centered, exponential random variables. For any isotropic random vector $X$ distributed uniformly on a convex body in $\R^d$, 
\begin{equation} \label{eq:CK-variance-unif}
\operatorname{Var}(|X|^2)\le V_d, \qquad V_d=\frac{4d(d+1)^2}{(d+3)(d+4)}.
\end{equation}
Equality is attained when $X$ is distributed uniformly on a regular simplex in isotropic position
\end{lem}

The following result is an immediate consequence of the uniform second-moment trace control by Brazitikos and E. Milman (Corollary 3.2, \cite{BMil26}), combined with the sharp variance bound \eqref{eq:CK-variance}. 
\begin{lem}\label{lem:central-gaussian-partition}
Let $\mu_t$ and $Z(t)$ be the Gaussian-tilted measure and corresponding partition function defined in \eqref{eq:Gaussian tilt}. Then we have
\begin{equation}\label{eq:central-gaussian-partition}
\frac{\log Z(t)}{d}\le-\frac{1-e^{-4t}}{8}.
\end{equation}
\end{lem}

\begin{proof}
Let $X_t$ be distributed according to $\mu_t$. Write $B_t=\E [X_t\otimes X_t]$. Differentiation gives 
$$
(\log Z)'(t)=-\frac{\tr (B_t)}{2}, \qquad t\ge 0.
$$
Under the variance bound \eqref{eq:CK-variance}, Corollary~3.2 in \cite{BMil26} gives 
$$
\frac{\tr (B_t)}{d}\ge e^{-4t}.
$$
Since $Z(0)=1$, integration then yields \eqref{eq:central-gaussian-partition}. 
\end{proof}

\subsection{Improved bounds on Shannon entropy growth}
Let $a, b>0$. Let $X, Y$ be i.i.d. log-concave random vectors in $\R^d$. Define the normalized sum $S=(aX+bY)/(a+b)$. Log-concavity allows us to convert the entropy difference $h(X)-h(S)$ into the relative entropy $D(S\|X)$. 
By introducing Gaussian tilts of $X$, the desired relative entropy bound reduces to estimating the log-partition function $\log Z(t)$ of the Gaussian-tilted distribution. Lemma \ref{lem:central-gaussian-partition} then immediately yields the first improved bound (see Theorem \ref{thm:Shannon-saving-short}). A refined estimate of $\log Z(t)$ in terms of the mean squared radius of the Gaussian-tilted distribution gives a further improvement (see Theorem \ref{thm:Shannon-saving-refined}).

\begin{thm}\label{thm:Shannon-saving-short}
Let $a, b>0$. Let $X, Y$ be i.i.d. log-concave random vectors in $\R^d$. Then
\begin{equation}\label{eq:Shannon-saving-short}
h(aX+bY)-h(X)\le d(\log(a+b)-\varepsilon(r)),
\end{equation}
where $\varepsilon(r)$ is defined by
\begin{equation*}\label{eq:loc-shannon}
\varepsilon(r)=\frac{r+(1-r)\log(1-r)}{8}, \qquad r=\frac{2ab}{(a+b)^2}.
\end{equation*}
Particularly, we have $\varepsilon(1/2)=(1-\log2)/16\simeq0.0191783$, and
$$
h(X+Y)-h(X)\le d(\log 2-\varepsilon(1/2)).
$$
\end{thm}

\begin{proof}
Note inequality \eqref{eq:Shannon-saving-short} is affine invariant. Thus we may assume that $X$ is isotropic, namely, $\E X=0$ and $\E [X\otimes X]=I_d$.  We write $S=\alpha X+\beta Y$, where $\alpha=a/(a+b)$, $\beta=b/(a+b)$. Then inequality \eqref{eq:Shannon-saving-short} can be rewritten as
\begin{equation}\label{eq:Shannon-saving-short-a}
h(X)-h(S)\ge d\varepsilon(r).
\end{equation}
Let $\mu$ and $\nu$ be the laws of $X$ and $S$, respectively. It is clear that $\nu\ll\mu$. Write $f=e^{-V}$ for the density of $\mu$. Convexity of $V$ gives
$$
\E V(S)\le\alpha\E V(X)+\beta\E V(Y)=h(X).
$$
Therefore, we have
\begin{equation}\label{eq:Shannon-saving-short-b}
 h(X)-h(S)\ge\E V(S)-h(S)=D(\nu\|\mu).
\end{equation}
Invoke the Gaussian-tilted measure $\mu_t$ in Lemma~\ref{lem:central-gaussian-partition}. One can check that
\begin{align*}
D(\nu\|\mu_t) &=D(\nu\|\mu)+\log Z(t)+\frac{t}{2}\E|S|^2.
\end{align*}
Since $X$ and  $Y$ are independent and isotropic, 
$$
\E|S|^2=(\alpha^2+\beta^2)d=(1-r)d.
$$
Combined with $D(\nu\|\mu_t)\ge0$ and \eqref{eq:central-gaussian-partition}, we obtain
\begin{equation*}\label{eq:BK-shannon-tilt}
 \frac{D(\nu\|\mu)}d\ge-\frac{\log Z(t)}d-\frac{t(1-r)}2
 \ge\frac{1-e^{-4t}}8-\frac{t(1-r)}2.
\end{equation*}
The maximum of the last quantity is $\varepsilon(r)=[r+(1-r)\log(1-r)]/8$, which is achieved at $t=-\log(1-r)/4$. Together with \eqref{eq:Shannon-saving-short-b}, this gives \eqref{eq:Shannon-saving-short-a}, and hence, \eqref{eq:Shannon-saving-short}.
\end{proof}

\begin{thm}\label{thm:Shannon-saving-refined}
For $0<c\le 1$ and $0\le u\le 1$, we define
\begin{equation}\label{eq:tau-delta}
\delta(r)=\frac12\int_0^r \max_{0\le c\le1}\tau_c(u)\,du, \qquad \tau_c(u)=c\bigl[1-(1-u)^2 e^{2cu}\bigr].
\end{equation}
Let $a, b>0$. Set $r=2ab/(a+b)^2$. For any i.i.d. log-concave random vectors $X, Y$ in $\R^d$, 
\begin{equation}\label{eq:Shannon-saving-refined}
h(aX+bY)-h(X)\le d(\log(a+b)-\delta(r)).
\end{equation}
Particularly, $\delta(1/2)\ge 0.0386061$, and
$$
h(X+Y)-h(X)\le d(\log 2-\delta(1/2)).
$$
\end{thm}

\begin{proof}
It proceeds by reducing the relative entropy, in a manner similar in spirit to the previous proof. Rather than lower-bounding the relative entropy by directly applying Lemma \ref{lem:central-gaussian-partition}, we express it as the integral of the decrease in the mean squared radius of the Gaussian-tilted measure. The rest of the proof is devoted to estimating this mean squared radius.

\textbf{Step 1: Reduction to relative entropy estimate.} Due to Theorem \ref{thm:weighted-transfer}, it suffices to prove \eqref{eq:Shannon-saving-refined} with uniform inputs, namely,
\begin{equation}\label{eq:Shannon-saving-refined-unif}
h(aU_K+bU_K)-h(U_K)\le d(\log(a+b)-\delta(r)),
\end{equation}
where $U_K$ and $V_K$ are independent random vectors uniformly distributed on a convex body $K\subset\R^d$. Since this inequality is affine invariant, we may assume that $K$ is in isotropic position, namely, $\E U_K=0$, $\Cov(U_K)=I_d$. 
Set $S_K=\alpha U_K+\beta V_K$, where $\alpha=a/(a+b),\, \beta=b/(a+b)$. Then we can rewrite \eqref{eq:Shannon-saving-refined-unif} as
\begin{equation*}\label{eq:Shannon-saving-refined-unif-a}
h(U_K)-h(S_K)\ge d\delta(r).
\end{equation*}
Write $\mu$ and $\nu$ for the laws of $U_K$ and $S_K$, respectively. So $\mu$ has constant density $|K|^{-1}$. Since $K$ is convex, $S_K$ is supported on $K$. Therefore, we have
$$
D_{\text{KL}}(\nu\|\mu)=\log|K|-h(S_K)=h(U_K)-h(S_K).
$$
Thus \eqref{eq:Shannon-saving-refined-unif} is further reduced to 
\begin{equation}\label{eq:Shannon-saving-refined-unif-b}
D_{\text{KL}}(\nu\|\mu)\ge d\delta(r).
\end{equation}

\textbf{Step 2: Integral representation as mean squared radius.} Let $\mu_t$ and $Z(t)$ be the Gaussian-tilted measure and corresponding partition function defined in \eqref{eq:Gaussian tilt}. Then
\begin{align*}
D_{\text{KL}}(\nu\|\mu_t) & =D_{\text{KL}}(\nu\|\mu)+\log Z(t)+\frac{t}{2}\,\E|S_K|^2.
\end{align*}
Independence and isotropy of $U_K$ and $V_K$ give 
$$
\E|S_K|^2=(1-r)d, \qquad r=\frac{2ab}{(a+b)^2}.
$$
Combined with the non-negativity of relative entropy and identity \eqref{eq:log-z-deriv} for $(\log Z)'(t)$, we obtain for all $T\ge 0$ that
\begin{equation}\label{eq:BK-shannon-tilt}
\frac{D_{\text{KL}}(\nu\|\mu)}d\ge-\frac{\log Z(T)}{d}-\frac{(1-r)T}{2}
=\frac{1}{2}\int_0^T\left(r-H(t)\right)\,dt.
\end{equation}
Here, $H(t)$, as defined by \eqref{eq:H-P}, measures the decrease of the mean squared radius of $\mu_t$. 

\textbf{Step 3. A variance bound.} Recall $W_s$ defined in \eqref{eq:w_t}. Our goal is to show that
\begin{equation}\label{eq:BK-tilt-directional-variance}
\operatorname{Var}\bigl(W_s(X_s)-s|X_s|^2\bigr)\le 4d \qquad \text{for all}~s\ge 0.
\end{equation}
Given $s\ge0$, we select integers $k>s\sup_{x\in K}|x|^2$.
Let $\Delta_k\subset\R^k$ be a regular simplex in isotropic position. Define
$$
\Pi_k=\left\{(x,y):x\in K,\ y\in a_k(x)\Delta_k\right\}, \qquad a_k(x)=\sqrt{1-\frac{s|x|^2}{k}}.
$$
Note $a_k(x)$ is concave. This implies that $\Pi_k$ is a convex body. Let $(X_k,Y_k)$ be a random vector uniformly distributed on $\Pi_k$. We write
$$
b^{(k)}=\E X_k,\qquad A^{(k)}=\operatorname{Cov}(X_k),\qquad
M_k=\E a_k(X_k)^2.
$$
Since the cross-covariance $\E(X_k-\E X_k)\otimes Y_k$ vanishes, 
$$
\big((A^{(k)})^{-1/2}(X_k-b^{(k)}),\ Y_k/\sqrt{M_k}\big)
$$
is an isotropic random vector uniformly distributed on an affine image of $\Pi_k$.
Write
$$
T_k=\left|(A^{(k)})^{-1/2}(X_k-b^{(k)})\right|^2+|Y_k|^2/M_k.
$$
Given \(X_k=x\), the vector \(Y_k\) is uniform on \(a_k(x)\Delta_k\). Therefore
\begin{align*}
\E[T_k|X_k]
&=\left|(A^{(k)})^{-1/2}(X_k-b^{(k)})\right|^2+\frac{k\,a_k(X_k)^2}{M_k},\\
\operatorname{Var}(T_k|X_k)&=\frac{V_k a_k(X_k)^4}{M_k^2}.
\end{align*}
Here, $V_k$ is given by \eqref{eq:CK-variance-unif}. Lemma \ref{lem:CK-variance} gives
$\operatorname{Var}(T_k)\le V_{k+d}$. Note $\E a_k(X_k)^4\ge M_k^2$. Apply the law of total variance to obtain
\begin{equation}\label{eq:BK-tilt-finite-fiber-variance}
\operatorname{Var}\left(\left|(A^{(k)})^{-1/2}(X_k-b^{(k)})\right|^2+\frac{k\,a_k(X_k)^2}{M_k}\right)\le V_{k+d}-V_k.
\end{equation}
Observe that
$$
\frac{k\,a_k(X_k)^2}{M_k}-k
=-\frac{s}{M_k}\bigl(|X_k|^2-\E|X_k|^2\bigr), \qquad M_k=1-\frac{s}{k}\E|X_k|^2{\longrightarrow}1.
$$
The density of $X_k$ is proportional to $a_k(x)^k\mathbf1_K(x)$.
Uniformly on $K$, we have
$$
\log\left(a_k(x)^k\right)=-\frac{s}{2}|x|^2+O_{s,K}(1/k).
$$
Therefore, the density of $X_k$ converges uniformly on $K$,
and in $L^1$, to the density of Gaussian tilt $\mu_s$. Therefore, we have
$b^{(k)}\to b_s$ and $A^{(k)}\to A_s$.
Positive definiteness of $A_s$ gives convergence of the inverse
square roots. The quadratic functions on the left of
\eqref{eq:BK-tilt-finite-fiber-variance}, after subtracting \(k\),
therefore converge uniformly on \(K\) to
$$
 W_s(x)-s\bigl(|x|^2-\E|X_s|^2\bigr).
$$
Their first and second moments converge as well. Since $V_j=4j-20+O(j^{-1})$, we have $V_{k+d}-V_k\to4d$. This proves the variance bound  \eqref{eq:BK-tilt-directional-variance}.

\textbf{Step 4. Derive an inequality for $H(t)$.}
Here, we establish a differential inequality relating $P(t)$ and $H(t)$, which are defined by \eqref{eq:H-P}. We recall $H'(t)$ and $P'(t)$ given by \eqref{eq:h_t-deriv} and \eqref{eq:p_t-deriv}, respectively, as follows
$$
H'(t)=\frac{\operatorname{Var}(|X_t|^2)}{2d}, \qquad P'(t)=\frac{\operatorname{Cov}(W_t(X_t),|X_t|^2)}{2d}.
$$
Write \(W_t(X_t)=(W_t(X_t)-t|X_t|^2)+t|X_t|^2\). By Cauchy--Schwarz's inequality and the variance bound \eqref{eq:BK-tilt-directional-variance}, we have
\begin{align*}
\operatorname{Cov}_t(W_t(X_t),|X_t|^2)
&\le\sqrt{\operatorname{Var}(W_t(X_t)-t|X_t|^2)\cdot \operatorname{Var}(|X_t|^2)} +t\operatorname{Var}(|X_t|^2)\\
&\le \sqrt{4d\cdot2dH'(t)}+2dtH'(t).
\end{align*}
Putting together to obtain
\begin{equation*}\label{eq:BK-tilt-differential-bound}
 P'(t)\le\sqrt{2H'(t)}+tH'(t).
\end{equation*}
For any \(0<c\le1\) and \(0\le t<c\), 
$$
\sqrt{2H'(t)}\le(c-t)H'(t)+\frac1{2(c-t)}.
$$
Consequently, we have
$$
P'(t)\le cH'(t)+\frac1{2(c-t)}.
$$
Since $P(0)=H(0)=0$, integrating this inequality gives
\begin{equation}\label{eq:P_t-upper}
P(t)\le cH(t)-\frac12\log\left(1-t/c\right).
\end{equation}
On the other hand, the determinant--trace inequality gives
$$
(\det A_t)^{1/d}\le\frac{\operatorname{tr}(A_t)}{d}=\frac{\E_t|X|^2-|b_t|^2}{d}\le1-H(t).
$$
This, combined with \eqref{eq:H-P} and \eqref{eq:P_t-upper}, gives 
\begin{equation*}\label{eq:P_t-bound}
-\log(1-H(t))\le P(t)\le cH(t)-\frac12\log(1-t/c).
\end{equation*}
Exponentiating both sides gives
\begin{equation}\label{eq:H_t-bound}
1-t/c\le (1-H(t))^2e^{2cH(t)}.
\end{equation}

\textbf{Step 5. Convert the inequality for $H$ into time estimate.}
Recall $\tau_c(u)$ defined in \eqref{eq:tau-delta}. We can rewrite inequality \eqref{eq:H_t-bound} as
$$
\tau_c(H(t))\le t,\qquad 0\le t<c.
$$
For any \(0<c\le1\) and $0\le u\le 1$, we have
$$
\tau_c'(u)=2c(1-u)e^{2cu}\bigl[1-c(1-u)\bigr]\ge0.
$$
Therefore, \(\tau_c\) is strictly increasing on \([0,1)\), with
\(\tau_c(0)=0\) and \(\tau_c(u)<c\).
Fix a level \(u\in[0,1)\). If \(t\le\tau_c(u)\), then
\(t<c\), and we have
\[
 \tau_c(H(t))\le t\le\tau_c(u).
\]
The monotonicity of \(\tau_c\) therefore gives
\begin{equation*}\label{eq:BK-tilt-time-certificate}
0\le t\le\tau_c(u)\quad\Longrightarrow\quad H(t)\le u.
\end{equation*}
Such an implication holds as \(c\) varies. Consequently, we have
\begin{equation}\label{eq:BK-tilt-time-envelope}
 [0,\ell(u)]\subseteq\{t\ge0:H(t)\le u\}, \qquad \ell(u)=\max_{0\le c\le 1}\tau_c(u).
\end{equation}

\textbf{Step 6. Choose the terminal time and integrate over levels.}
In the relative entropy bound \eqref{eq:BK-shannon-tilt}, the integrand is
$r-H(t)$. Therefore, we choose a terminal time on which this
integrand is nonnegative. Set
$$
T=\ell(r)=\max_{0\le c\le 1}\tau_c(r).
$$
A parameter attaining this maximum gives $H(t)\le r$ for
all $t\in[0,T]$. For $0\le u\le r$, monotonicity gives
$\ell(u)\le\ell(r)=T$. Therefore,
\begin{equation}\label{eq:time-est}
 [0,\ell(u)]\subseteq\{t\in[0,T]:H(t)\le u\}.
\end{equation}
For $0\le t\le T$, we write
$$
r-H(t)=\int_0^{r}\mathbf1_{\{H(t)\le u\}}\,du.
$$
Apply Tonelli's theorem and \eqref{eq:time-est} to obtain
$$
 \begin{aligned}
\int_0^T\left(r-H(t)\right)\,dt
&=\int_0^{r}\left|\{t\in[0,T]:H(t)\le u\}\right|\,du\ge\int_0^{r}\ell(u)\,du.
\end{aligned}
$$
This inequality and \eqref{eq:BK-shannon-tilt} gives the bound
\begin{equation*}\label{eq:BK-tilt-parameter-family}
\frac{D_{\text{KL}}(\nu\|\mu)}d\ge\frac12\int_0^{r}\max_{0\le c\le 1}\tau_c(u)\,du=\delta(r).
\end{equation*}
This proves \eqref{eq:Shannon-saving-refined-unif-b}, and hence, \eqref{eq:Shannon-saving-refined-unif} and \eqref{eq:Shannon-saving-refined}.
\end{proof}

\begin{rmk}
To make an explicit comparison with the bound in  Theorem \ref{thm:Shannon-saving-short}, we choose $c=-\log(1-u)/2u$ for each $0<u\le r$. Then we have $e^{2cu}=1/(1-u)$ and $\tau_c(u)=-\frac{1}{2}\log(1-u)$. Integrating yields
$$
\delta(r)\ge-\frac{1}{4}\int_0^r\log(1-u)du=\frac{r+(1-r)\log(1-r)}{4}=2\varepsilon(r).
$$
For equal weights, we have $r=1/2$. Choosing $c=3/5$ on $[0,1/3]$
and $c=3/4$ on $[1/3,1/2]$, we obtain the explicit lower bound
$$
\delta(1/2)\ge\frac12\left(
\int_0^{1/3}\tau_{3/5}(u)\,du+
\int_{1/3}^{1/2}\tau_{3/4}(u)\,du\right)\simeq0.0386061.
$$
\end{rmk}


\section{Weighted differences}
\label{sec:BK-weighted-difference}

Let $X$ and $Y$ be independent log-concave random vectors taking values in $\R^d$ with densities $f$ and $g$, respectively. Let $\alpha, \beta>0$ with $\alpha+\beta=1$. In this section, we establish sharp bounds on R\'enyi entropies $h_p(\alpha X-\beta Y)$ in terms of $h_p(X), h_p(Y)$ and a mismatch term, which is defined by
\begin{equation}\label{eq:BK-diff-overlap}
 J(z)=\int_{\R^d} f(x)^\beta g(x+z)^\alpha\,dx,\qquad
 J_*=\max_{z\in\R^d}J(z).
\end{equation}

\begin{lem}\label{lem:BK-diff-overlap}
For any two probability densities $f$ and $g$, the function \(J\) is continuous and tends to zero at infinity. Its maximum satisfies \(0<J_*\le1\), and \(J_*=1\) if and only if
$f$ and $g$ agree almost everywhere after a translation.
\end{lem}

\begin{proof}
Set \(F=f^\beta\) and \(G=g^\alpha\). Then \(\|F\|_{1/\beta}=\|G\|_{1/\alpha}=1\). Note \(1/\beta\) and \(1/\alpha\) are conjugate. H\"older's inequality gives
\(0\le J(z)\le 1\) for every \(z\).

\textbf{Continuity.} 
For \(z,h\in\R^d\), H\"older's inequality and translation invariance yield
\begin{align*}
|J(z+h)-J(z)| &\le \|F\|_{1/\beta}\cdot\|G(\cdot+z+h)-G(\cdot+z)\|_{1/\alpha}\\
&= \|G(\cdot+h)-G\|_{1/\alpha}\to 0\qquad \text{as}~h\to 0.
\end{align*}
Here, we use the fact that translations are continuous in $L^{1/\alpha}$ because $1/\alpha<\infty$. (This essentially follows from that $G$ can be approximate in $L^{1/\alpha}$ by continuous functions on compact supports).

\textbf{Decay at infinity.} Fix \(R>0\) and suppose \(|z|>2R\). We split the integral into \(\{|x|>R\}\) and \(\{|x|\le R\}\). In the first region, we use H\"older's inequality and the unit integral of \(g\). In the second region, we apply H\"older's inequality, use the unit integral of \(f\), and change variable
to \(y=x+z\). Together these estimates give
\begin{align*}
J(z) 
&\le \left(\int_{|x|>R} f(x)dx\right)^\beta+\left(\int_{|y|\ge R}g(y)dy\right)^\alpha.
\end{align*}
Both terms tend to zero as \(R\to\infty\), thus \(J(z)\to0\) as \(|z|\to\infty\).

\textbf{Positivity and attainment.} Tonelli's theorem gives
\[
 \int_{\R^d}J(z)\,dz
 =\left(\int_{\R^d} f(x)^\beta\,dx\right)
  \left(\int_{\R^d} g(y)^\alpha\,dy\right)>0.
\]
Both factors are strictly positive. Consequently, \(J(z_0)>0\) for some \(z_0\). By decay, there is a closed ball containing \(z_0\) outside which \(J(z)<J(z_0)/2\).
The maximum on that ball exists by continuity and is a global
maximum. In particular, it holds that \(0<J_*\le 1\).

\textbf{Equality.} If \(J_*=1\), let \(z_*\) attain the maximum. The equality
condition in H\"older's inequality says that \(F^{1/\beta}=f\)
and \(G(\cdot+z_*)^{1/\alpha}=g(\cdot+z_*)\) are proportional
almost everywhere. Since their integrals are both one, they must agree
almost everywhere. Conversely, if \(f=g(\cdot+z_*)\) almost
everywhere for some \(z_*\), then
\(J(z_*)=\int_{\R^d} f(x)^{\alpha+\beta}\,dx=1\).
\end{proof}

We next state two lemmas from \cite{FMW16}, whose proofs can be found in that reference. The first is a standard fact about the so-called \textit{perspective function} in convex analysis; the second concerns the log-concavity of moments of log-concave functions.

\begin{lem}\label{lem:perspective}
If $U: \R^d\to \R\cup \{\infty\}$ is a convex function, then the perspective function
$$
V(x, t):=tU(x/t)
$$
is convex on $\R^d\times (0, \infty)$. 
\end{lem}

\begin{lem}\label{lem:FMW-log-concave}
If $f$ is log-concave on $\R^d$, then the function
$$
G(p):=p^d\int_{\R^d}f(x)^pdx
$$
is log-concave on $(0, \infty)$. 
\end{lem}

For \(t\ge0\), we set $r_t=\beta+\alpha t$, $s_t=\alpha+\beta t$. For $y,z\in\R^d$, we define
\begin{equation}\label{eq:BK-diff-perspective}
H_{y,z}(t)=\int_{\R^d}
f\left(\frac{\beta x+ty}{r_t}\right)^{r_t}
g\left(\frac{\alpha x-ty}{s_t}+z\right)^{s_t}\,dx.
\end{equation}

\begin{lem} \label{lem:BK-diff-interpolation}
For any fixed \(y,z\in\R^d\), the function $H_{y,z}(t)$ is log-concave on \([0,\infty)\), and
\[
 H_{y,z}(0)=J(z),\qquad H_{y,z}(1)=\phi_z(y),
\]
where \(\phi_z\) is the density of \(\alpha X-\beta(Y-z)\).
For \(t>0\), we have
\begin{equation}\label{eq:BK-diff-mass}
N(t):=\int_{\R^d} H_{y,z}(t)\,dy=\left(\frac{r_ts_t}{t}\right)^d \int_{\R^d}f(x)^{r_t}dx\int_{\R^d}g(y)^{s_t}dy.
\end{equation}
The function \(y\mapsto H_{y,z}(t)/N(t)\) is the density of
$$
\frac{\alpha r_t}{t}X_t-\frac{\beta s_t}{t}Y_{t,z},
$$
where $X_t$ and $Y_{t,z}$ are independent random vectors with densities proportional to $f^{r_t}$ and  $g(\cdot+z)^{s_t}$, respectively. 
\end{lem}

\begin{proof}
Consider the random vectors $U_t, V_t$ defined by
$$
U_t=\frac{\alpha r_t}{t}X_t-\frac{\beta s_t}{t}Y_{t,z}, \qquad V_t=r_tX_t+s_tY_{t, z}.
$$
Clearly, $(U_t, V_t)$ is the affine image of $(X_t, Y_{t, z})$ under the invertible map $T:\R^{2d}\to \R^{2d}$,
$$
T=
\begin{pmatrix}
\frac{\alpha r_t}{t} I_d & -\frac{\beta s_t}{t} I_d \\
r_tI_d & s_tI_d
\end{pmatrix}.
$$
Here, $I_d$ is the $d\times d$ identity matrix. Since $X_t, Y_{t, z}$ are independent log-concave in $\R^d$, $(X_t, Y_{t, z})$ is log-concave in $\R^{2d}$ with density proportional to $f^{r_t}(x)g(y+z)^{s_t}$ for $x, y\in\R^d$. Since log-concavity is preserved by affine transformation, $(U_t, V_t)$ is log-concave and its joint density is given by
$$
N(t)^{-1}f^{r_t}\left(\frac{tu+\beta v}{r_t}\right)g^{s_t}\left(\frac{-tu+\alpha v}{s_t}+z\right).
$$
Changing the variables $(u, v)\mapsto (y, x)$ and integration along $x$ gives the density of $U_t$, which is exactly $H_{y, z}(t)/N(t)$. Particularly, for $t=1$, we have $r_1=s_1=1$ and $N(1)=1$. Consequently, the density of $U_1=\alpha X-\beta(Y-z)$ is $H_{y, z}(1)$. 

Write \(f=e^{-F}\) and \(g=e^{-G}\), where $F$ and $G$ are convex. The negative logarithm of the integrand in
\eqref{eq:BK-diff-perspective} is
$$
r_t F\left(\frac{\beta x+ty}{r_t}\right)+s_t G\left(\frac{\alpha x-ty}{s_t}+z\right).
$$
For fixed \(y,z\), both $\beta x+ty$ and $r_t$ are affine in \((x,t)\). Thus, the first term is the composition of the perspective function of $F$ and an affine function of $(x, t)$. Since $F$ is convex, by Lemma \ref{lem:perspective}, its perspective function is also convex. Thus the first term is convex in $(x, t)$. The same statement holds for the second term. Thus, the integrand in \eqref{eq:BK-diff-perspective} is log-concave in $(x, t)$. Then, Pr\'ekoa-Leindler's inequality yields the log-concavity of $H_{y, z}(t)$ for $t\in [0, \infty)$. 
\end{proof}

Lemma \ref{lem:BK-diff-interpolation} extends Lemma 8 in \cite{HZZZ26} from weighted difference of tilted log-affine random vectors to general log-concave random vectors. This enables us to prove the following generalized result without requiring an exponential lifting argument.


\begin{thm}\label{thm:BK-diff-sharp}
Let $\alpha, \beta>0$ with $\alpha+\beta=1$. Let $X, Y$ be independent log-concave random vectors in $\R^d$. For \(1\le p\le\infty\), we have
\begin{equation}\label{eq:BK-diff-main}
h_p(\alpha X-\beta Y)\le \alpha h_p(X)+\beta h_p(Y)-\log J_*.
\end{equation}
Moreover, the inequality is sharp (which will be addressed in Remark \ref{rmk:sharpness}).
\end{thm}

\begin{proof}
We prove the statement for $1<p<\infty$. Taking limits gives the cases $p=1, \infty$. Choose \(z\) such that \(J(z)>0\). Since $H_{y, z}(t)$ is log-concave in $t$, $H_{y, z}(0)=J(z)$ and $H_{y, z}(1)=\phi_z(y)$, which is the density of $\alpha X-\beta(Y-z)$, we have
\[
 \phi_z(y)^p\ge J(z)^{p-1}H_{y,z}(p).
\]
Integrate over $y$ and apply \eqref{eq:BK-diff-mass} to obtain 
\begin{align}\label{eq:phi-lower}
\int_{\R^d}\phi_z(y)^pdy &\ge J(z)^{p-1}\int_{\R^d}H_{y,z}(p)dy\notag\\
&=J(z)^{p-1}\left(\frac{r_ps_p}{p}\right)^d\int_{\R^d}f(x)^{r_p}dx\int_{\R^d}g(y)^{s_p}dy.
\end{align}
Write
$$
\Phi_f(t)=\log\left(t^d\int_{\R^d}f(x)^tdx\right), \qquad \Phi_g(t)=\log\left(t^d\int_{\R^d}g(y)^tdy\right).
$$
By the log-concavity of $f, g$ and Lemma \ref{lem:FMW-log-concave}, the functions $\Phi_f(t)$ and $\Phi_g(t)$ are log-concave. Together with $r_p=\beta\cdot 1+\alpha\cdot p$, $s_p=\alpha\cdot 1+\beta \cdot p$, we obtain
\begin{align*}
\Phi_f(r_p) &\ge \beta\Phi_f(1)+\alpha\Phi_f(p),\\
\Phi_{g}(s_p) &\ge \alpha\Phi_{g}(1)+\beta\Phi_{g}(p).
\end{align*}
Adding and exponentiating both sides gives
$$
\left(\frac{r_ps_p}{p}\right)^d\int_{\R^d}f(x)^{r_p}dx\int_{\R^d}g(y)^{s_p}dy\ge \left(\int_{\R^d}f(x)^pdx\right)^\alpha\left(\int_{\R^d}g(y)^pdy\right)^\beta.
$$
This, together with \eqref{eq:phi-lower}, gives
$$
\int_{\R^d}\phi_z(y)^pdy\ge J(z)^{p-1}\left(\int_{\R^d}f(x)^pdx\right)^\alpha\left(\int_{\R^d}g(y)^pdy\right)^\beta.
$$
Taking logarithms, dividing by \(1-p<0\), and maximizing \(J(z)\) over
\(z\), we obtain
$$
h_p(\alpha X-\beta(Y-z))\le \alpha h_p(X)+\beta h_p(Y)-\log J_*.
$$
Then inequality \eqref{eq:BK-diff-main} follows from the translation invariance of entropy.
\end{proof}

\begin{rmk}\label{rmk:sharpness}
Let \(U,V\) be independent exponential random variables with rates
\(\lambda,\mu>0\), respectively. Direct integration gives
\[
 J(z)=\frac{\lambda^\beta\mu^\alpha}{\beta\lambda+\alpha\mu}
 \begin{cases}
 e^{-\alpha\mu z},&z\ge0,\\
 e^{\beta\lambda z},&z<0 .
 \end{cases}
\]
Its maximum is attained at zero. The density of \(\alpha U-\beta V\) is
\[
 \frac{\lambda\mu}{\beta\lambda+\alpha\mu}
 \begin{cases}
 e^{-\lambda y/\alpha},&y\ge0,\\
 e^{\mu y/\beta},&y<0 .
 \end{cases}
\]
Direct calculations give
\begin{align*}
h_p(U) &= -\log\lambda+\frac{\log p}{p-1},\\
h_p(V) &= -\log\mu+\frac{\log p}{p-1},\\
h_p(\alpha U-\beta V) &= \log\left(\frac{\alpha}{\lambda}+\frac{\beta}{\mu}\right)+\frac{\log p}{p-1}.
\end{align*}
One can check that equality in \eqref{eq:BK-diff-main} holds. Products give equality
in every dimension.
\end{rmk}

\begin{rmk}
One can introduce a free parameter \(0<\eta<1\) and redefine the rates \(r_t,s_t\) in
\eqref{eq:BK-diff-perspective} by $r_t=\eta+(1-\eta)t$, $s_t=1-\eta+\eta t$. 
The numerators remain \(\beta x+ty\) and \(\alpha x-ty\). Then the initial value of $H_{y, z}(t)$ is
$$
J_\eta(z)=\int_{\R^d}f\left(\frac{\beta x}{\eta}\right)^\eta g\left(\frac{\alpha x}{1-\eta}+z\right)^{1-\eta}\,dx, \qquad J_{\eta,*}=\max_{z\in\R^d} J_\eta(z).
$$
The positive maximum exists by the argument in
Lemma~\ref{lem:BK-diff-overlap}. The statement of Lemma~\ref{lem:BK-diff-interpolation} still holds. The argument in Theorem \ref{thm:BK-diff-sharp} then leads to
\begin{equation}\label{eq:BK-diff-free}
h_p(\alpha X-\beta Y)\le (1-\eta)h_p(X)+\eta h_p(Y)-\log J_{\eta,*},\qquad 1\le p\le\infty.
\end{equation}
The choice \(\eta=\beta\) recovers Theorem~\ref{thm:BK-diff-sharp}. H\"older's inequality
gives
\[
 J_\eta(z)\le
 \left(\frac{\eta}{\beta}\right)^{d\eta}
 \left(\frac{1-\eta}{\alpha}\right)^{d(1-\eta)}.
\]
Equality is attained when the two dilated
densities coincide, and it can exceed one.
\end{rmk}

\begin{rmk}
Let $U, V$ be independent copy of a log-concave random vector with density $f$ on $\R^d$. Apply Theorem \ref{thm:BK-diff-sharp} to $X=U, Y=-V$. We obtain
$$
h_p(\alpha U+\beta V)\le h_p(U)-\log J_{\alpha, \beta}(f),
$$
where
$$
J_{\alpha, \beta}(f)=\max_{z\in\R^d} \int_{\R^d}f(x)^\beta f(z-x)^\alpha dx=\|f^\alpha\ast f^\beta\|_\infty.
$$
Moreover, for $0<\eta<1$, we set $r_t=\eta+(1-\eta) t$, $s_t=(1-\eta)+\eta t$, and define
$$
H_{y}(t)=\int_{\R^d}
f\left(\frac{\beta x+ty}{r_t}\right)^{r_t}
f\left(\frac{-\alpha x+ty}{s_t}\right)^{s_t}\,dx.
$$
One can follow the arguments in Lemma \ref{lem:BK-diff-overlap} and Theorem \ref{thm:BK-diff-sharp} to show that
$$
h_p(\alpha X+\beta Y)\le h_p(X)-\log \sup_{z\in\R^d}J_\eta(z),
$$
where
$$
J_\eta(z)=\int_{\R^d}f\left(z+\frac{\beta x}{\eta}\right)^\eta f\left(z-\frac{\alpha x}{1-\eta}\right)^{1-\eta}dx.
$$
The reflected overlap gives an order-independent estimate. 
\end{rmk}

\begin{coro}\label{coro:BK-diff-iid}
Let $\alpha, \beta>0$ with $\alpha+\beta=1$. Let $X, Y$ be independent copies of a log-concave random vector in $\R^d$. For \(1\le p\le\infty\), we have
\begin{equation}\label{eq:BK-diff-iid}
 h_p(\alpha X-\beta Y)\le h_p(X).
\end{equation}
Moreover, the bound is sharp.
\end{coro}

\begin{proof}
Apply Theorem~\ref{thm:BK-diff-sharp} with \(g=f\), for which we have
\(J_*=J(0)=1\).
\end{proof}

This recovers the weighted inequality of Han, Zhan, Zhou, and Zhu
\cite[Theorem~3]{HZZZ26}. Their work also gives an equality
classification.

\begin{rmk}[Why a mismatch term is necessary]\label{rmk:BK-diff-necessity}
For two probability densities $u, v$ on $\R^d$, the R\'enyi divergence $D_\lambda(u\| v)$ of order $\lambda$ of $u$ to $v$ is
$$
D_\lambda(u\| v)=\frac{1}{\lambda-1}\log\int_{\R^d} u(x)^\lambda v(x)^{1-\lambda}dx.
$$
Write \(g_z(x)=g(x+z)\), then the mismatch term $J(z)$ in \eqref{eq:BK-diff-main} is
$$
-\log J(z)=\alpha D_\beta(f\|g_z)=\beta D_\alpha(g_z\|f).
$$
The following example shows that this mismatch term is necessary. 
Take two independent Gaussian random vectors \(U,V\) in $\R^2$ with
covariance matrices \(\operatorname{diag}(L^2,L^{-2})\) and
\(\operatorname{diag}(L^{-2},L^2)\), respectively, where \(L\ge1\). One can check that
\begin{align*}
h_p(U)&=h_p(V)=\log(2\pi)+\frac{\log p}{p-1},\\
h_p(U-V) &=\log(2\pi)+\frac{\log p}{p-1}+\log (L^2+L^{-2}). 
\end{align*}
Thus, even at fixed input entropies, the output entropy can be unbounded. In this case, we have $J_*=2/(L^2+L^{-2})$. 
\end{rmk}

{\bf Acknowledgement.} We thank Bang-Xian Han and Zhuo-Nan Zhu for valuable discussions and for sharing their manuscript \cite{HZZZ26} before it was posted on arXiv. The work is supported by the National Natural Science Foundation of China (NSFC) grant 62201175.

{\bf AI Declaration.} AI tools were used extensively in this work. The respective main contributions of the authors and AI tools are specified below.
\begin{itemize}
\item \textbf{Weighted sums.} The authors observed the quantitative relationship between the min-entropy increments of equal-weight log-concave sums and the classical K\"ovner-Besicovitch measure of symmetry for convex bodies. This is the equal-weight case of Theorem \ref{thm:weighted-KB-equivalence}. The authors gave a sketch of the proof, and the complete proof was provided by GPT-6.2. This served as the starting point for our study of entropy increments of log-concave sums. Later, GPT-6.2 was used to extend it to general R\'enyi orders with equal weights, and eventually to Theorem \ref{thm:weighted-transfer} with a unified proof. The authors were impressed by the form of $Q_p(A, B)$ involving convolutions and interpolations of two convex bodies, which is due to GPT-6.2. The authors find it rather surprising that the direct second-moment approach (Section \ref{sec:2nd-moment}) for establishing an exponentially improved bound on the K\"ovner-Besicovitch measure of symmetry, identified by GPT-6.2, had not been noticed by experts in the field. The results on Shannon entropy increments (Theorems \ref{thm:Shannon-saving-short} and \ref{thm:Shannon-saving-refined}) were obtained by GPT-6.2.
\item \textbf{Weighted differences.} The authors noticed that the arguments in Lemmas 8 and 9 of \cite{HZZZ26} do not essentially rely on log-affinity and should be generalizable to general log-concave densities without requiring the exponential lift argument in Section IV of \cite{HZZZ26}. GPT-6.2 provided the proof and extended it to weighted log-concave sums of non-i.i.d. summands.
\end{itemize}

GPT-6.2 was also used to polish the introduction, whose first draft was written by the authors. The authors have carefully reviewed the reasoning line by line and revised the proofs to enhance their clarity and presentation. They believe that the arguments are mathematically sound and take full responsibility for the contents of the present manuscript.


\bibliographystyle{plain}

\begin{thebibliography}{99}

\bibitem{APZ26}
D. Aiger, S. Har-Peled, and G. \u{Z}u\u{z}i\'c. 
\newblock Hadwiger’s covering conjecture in three dimensions.
\newblock arXiv:2611.32334, 2026. 






\bibitem{Bie26}
P. Bizeul.
\newblock The slicing conjecture via small ball estimates.
\newblock  to appear in \emph{Ann. Probab.}, arXiv:2501.06854.




\bibitem{BC15}
S. G. Bobkov and G. P. Chistyakov. 
\newblock Entropy power inequality for the R\'enyi entropy.
\newblock \emph{IEEE Trans. Inform. Theory}, \textbf{61} (2015), no.~2, 708–714.

\bibitem{BM12}
S.~G. Bobkov and M.~Madiman.
\newblock Reverse Brunn--Minkowski and reverse entropy power inequalities for convex measures.
\newblock \emph{J. Funct. Anal.} \textbf{262} (2012), no.~7, 3309--3339.




\bibitem{Bra26}
S. Brazitikos. 
\newblock A deterministic proof of the slicing theorem.
\newblock arXiv:2608.14342, 2026.

\bibitem{BMil26}
S. Brazitikos and E. Milman.
\newblock Thin-shell implies small-ball deviation via Gaussian tilts.
\newblock to appear in {\em Journal d'Analyse Mathematique}, arXiv:2608.20816.


\bibitem{CHMT24}
M. Campos, P. van Hintum, R. Morris, and M. Tiba. 
\newblock Towards Hadwiger’s conjecture via Bourgain slicing.
\newblock {\em Int. Math. Res. Not. IMRN} (2024), no. 10, 8282--8295.


\bibitem{CS65}
G.~D. Chakerian and S.~K. Stein. 
\newblock On Measures of Symmetry of Convex Bodies. 
\newblock {\em Canad. J. Math.} \textbf{17} (1965), 497--504. 


\bibitem{CK26}
Y. Chen and B. Klartag.
\newblock Digesting the proof of the sharp thin-shell inequality.
\newblock arXiv:2607.23307, 2026.








\bibitem{FMW16}
M. Fradelizi, M. Madiman, and L. Wang.
\newblock Optimal concentration of information content for log-Concave densities.
\newblock in C. Houdré et al. (eds.), \emph{High Dimensional Probability VII}, Progress in Probability 71, Springer, 2016


\bibitem{FL25}
Z. Fu and J. Li.
\newblock A reverse entropy power inequality for i.i.d. log-concave random variables.
\newblock \href{https://arxiv.org/abs/2510.09206v4}{arXiv:2510.09206v4}, 2026.

\bibitem{Gar02}
R.~J. Gardner.
\newblock The Brunn-Minkowski inequality.
\newblock {\em Bull. Amer. Math. Soc.} \textbf{39} (2002), 355-405


\bibitem{Gru63}
B. Gr\"unbaum. 
\newblock Measures of symmetry for convex sets. 
\newblock in ``Convexity Proc.," Sympos. Pure Math., Vol. 7, pp. 233--270, Amer. Math. Soc. Providence, RI, 1963.


\bibitem{HZZZ26}
B.-X.~Han, G.~Zhan, C.~Zhou, and Z.-N.~Zhu.
\newblock Sharp Rogers--Shephard inequalities for R\'enyi entropy.
\newblock \href{https://arxiv.org/abs/2610.15716}{arXiv:2610.15716}, 2026.




\bibitem{HSTV22}
H. Huang, B. Slomka, T. Tkocz, and B. Vritsiou. 
\newblock Improved bounds for Hadwiger's covering problem via thin-shell estimates.
\newblock {\em J. Eur. Math. Soc.} (JEMS) \textbf{24} (2022), 1431--1448.

\bibitem{KL25}
B. Klartag and J. Lehec.
\newblock Thin-shell bounds via parallel coupling. 
\newblock arXiv:2507.15495, 2025.


\bibitem{Lev55}
F. W. Levi. 
\newblock \"{U}berdeckung eines eibereiches durch parallelverschiebung seines offenen kerns, \newblock \emph{Arch. Math.} \textbf{6} (1955), 369--370.


\bibitem{Li18}
J. Li. 
\newblock R\'enyi entropy power inequality and a reverse, 
\newblock {\em Studia Math.} \textbf{242} (2018), 303-319.

\bibitem{MMX17}
M.~Madiman, J.~Melbourne, and P.~Xu.
\newblock Forward and reverse entropy power inequalities in convex geometry.
\newblock In \emph{Convexity and Concentration}, IMA Volumes in Mathematics
and its Applications, vol.~161, Springer, 2017, pp.~427--485.


\bibitem{MK18}
M.~Madiman and I.~Kontoyiannis.
\newblock Entropy bounds on abelian groups and the Ruzsa divergence.
\newblock \emph{IEEE Trans. Inform. Theory} \textbf{64} (2018), no.~1, 77--92.

\bibitem{MT21}
J.~Melbourne and T.~Tkocz.
\newblock Reversals of R\'enyi entropy inequalities under log-concavity.
\newblock \emph{IEEE Trans. Inform. Theory} \textbf{67} (2021), no.~1, 45--51.

\bibitem{Mil86}
V.~D. Milman.
\newblock In{\'e}galit{\'e} de brunn-minkowski inverse et applicationsa la
  th{\'e}orie locale des espaces norm{\'e}s.
\newblock {\em C. R. Acad. Sci. Paris S\'er. I Math.} \textbf{302} (1986), 25--28.

\bibitem{MP00}
V. D. Milman and A. Pajor. 
\newblock Entropy and asymptotic geometry of non-symmetric convex bodies.
\newblock {\em Adv. Math.} \textbf{152} (2000), 314--335.

\bibitem{AI26}
OpenAI. 
\newblock A sharp entropy bound and the simplex inequality for isotropic constants, preprint, 2026.

\bibitem{Rog57}
C. A. Rogers.
\newblock A note on coverings.
\newblock \emph{Mathematika.} \textbf{4} (1957), 1–6.

\bibitem{RS57}
C. A. Rogers and G. C. Shephard.
\newblock The difference body of a convex body.
\newblock \emph{Arch. Math.} \textbf{8} (1957), 220--233.

\bibitem{Sha48}
C. E. Shannon. 
\newblock A mathematical theory of communication. 
\newblock \emph{Bell System Tech. J.} \textbf{27} (1948), 379–423,
623–656.

\bibitem{Sta59}
A.~J. Stam.
\newblock Some inequalities satisfied by the quantities of information of Fisher and Shannon.
\newblock \emph{Information and Control} \textbf{2} (1959), 101--112.


\end{thebibliography}

\end{document}